\documentclass[pdflatex,sn-mathphys-num]{sn-jnl}

\usepackage{graphicx}%
\usepackage{multirow}%
\usepackage{amsmath,amssymb,amsfonts}%
\usepackage{amsthm}%
\usepackage{mathrsfs}%
\usepackage[title]{appendix}%
\usepackage{xcolor}%
\usepackage{textcomp}%
\usepackage{manyfoot}%
\usepackage{booktabs}%
\usepackage{algorithm}%
\usepackage{algorithmicx}%
\usepackage{algpseudocode}%
\usepackage{listings}%
\usepackage{upgreek}%
\usepackage[T1]{fontenc}

\theoremstyle{thmstyleone}%
\theoremstyle{thmstyletwo}%

\theoremstyle{thmstylethree}%

\definecolor{redline}{rgb}{0.7,0,0.0.4}

\begin{document}

\title[Article Title]{Observation of transitions between quasi-bound and true bound states in the continuum at a metasurface boundary}


\author[1]{\fnm{Huayu} \sur{Bai}}\email{huayu.bai@aalto.fi}

\author[1]{\fnm{Timo} \sur{Stolt}}\email{timo.stolt@aalto.fi}

\author[2]{\fnm{Seyed Ahmad} \sur{Shahahmadi}}\email{ahmad.shahahmadi@aalto.fi}

\author[3]{\fnm{Juan} \sur{C. Arias-Muñoz}}\email{juancamilo.arias@aalto.fi}

\author[3]{\fnm{Zhipei} \sur{Sun}}\email{zhipei.sun@aalto.fi}

\author[2]{\fnm{Jani} \sur{Oksanen}}\email{jani.oksanen@aalto.fi}

\author[1]{\fnm{Andriy} \sur{Shevchenko}}\email{andriy.shevchenko@aalto.fi}

\author*[1]{\fnm{Radoslaw} \sur{Kolkowski}}\email{radoslaw.kolkowski@aalto.fi}

\affil[1]{\orgdiv{Department of Applied Physics}, \orgname{Aalto University}, \orgaddress{\street{P.O.Box 13500}, \postcode{FI-00076}, \city{Aalto}, \country{Finland}}}

\affil[2]{\orgdiv{Department of Electronics and Nanoengineering}, \orgname{Aalto University}, \orgaddress{\street{P.O.Box 13500}, \postcode{FI-00076}, \city{Aalto}, \country{Finland}}}

\affil[3]{\orgdiv{Engineered Nanosystems Group}, \orgname{Aalto University}, \orgaddress{\street{P.O.Box 13500}, \postcode{FI-00076}, \city{Aalto}, \country{Finland}}}


\abstract{Photonic quasi-bound states in the continuum (qBICs) have attracted significant research interest due to their exceptional capability to trap light in low-dimensional periodic structures like photonic crystal slabs and metasurfaces. However, in most studies on qBICs, the structures and optical fields trapped in them are considered to be infinite in space and time, neglecting the boundary effects that are necessarily present in realistic samples. In this work, using spectrally and time-resolved nonlinear imaging in the real and momentum space, we monitor the evolution of pulsed qBIC excitations in a finite-sized periodic metasurface and observe reflection of a qBIC pulse from the metasurface boundary. We discover that, upon reflection, the qBIC pulse can undergo a transition towards an ideal bound state in the continuum (BIC). The ideal BIC differs from the original qBIC by the opposite group velocity, but its phase velocity is only slightly different and has the same sign as that of the qBIC. This effect, which we call boundary-mediated qBIC-to-BIC transition, occurs on a picosecond time scale and results in a significant slowdown of the exponential decay of the field, boosting the quality ({\unboldmath $Q$}) factor from 2000 to 60000. Our findings shed light on spatiotemporal dynamics of nonlocal BIC excitations in finite-sized metasurfaces, demonstrating a convenient pathway to accessing perfectly dark resonances with ultrahigh {\unboldmath $Q$} factors.}




\maketitle

\section*{Introduction}\label{intro}

Optical metasurfaces are two-dimensional periodic arrangements of scatterers (called meta-atoms) that have been established as a versatile platform for controlling light through engineered optical resonances~\cite{kuznetsov24,schulz24}. Among various types of resonances, quasi-bound states in the continuum (qBICs) have attracted particular scientific interest~\cite{koshelev19_,azzam21,kang23}, playing an increasing role in applications ranging from nonlinear optics~\cite{carletti19} and sensing~\cite{silva18} to tailored light emission~\cite{schiattarella24} and lasing~\cite{kodigala17}. These states are not completely decoupled from their surroundings and therefore, exhibit finite $Q$ factors, but they deviate only slightly from ideal bound states in the continuum (BICs). Through cancellation of outgoing radiation by destructive interference, qBICs can approach the regime of a true BIC, in which they can theoretically have unlimited $Q$ factors despite residing within the radiation continuum~\cite{hsu13,hsu16,koshelev19}. This presents a fundamental challenge: an ideal BIC is decoupled from the far-field and cannot be directly excited by external illumination~\cite{monticone19}. Therefore, metasurfaces supporting BICs are intentionally modified by introducing a structural asymmetry~\cite{koshelev18,overvig20}, converting BICs into qBICs and finding an optimal trade-off between the $Q$ factor and the far-field coupling efficiency. 

Metasurfaces that host qBICs are usually designed and studied within their frequency-domain descriptions, neglecting their finite dimensions. In other words, they are considered to be infinite in the lateral directions, and the optical fields excited in them are assumed to be harmonic plane waves with constant amplitudes that do not change in time. Although this approximation is very useful, it is not valid in all scenarios that are relevant for cutting-edge applications, such as ultrafast nonlinear phenomena~\cite{karl20,bahar22} and/or integration of compact qBIC structures into photonic chips~\cite{yu19}. In fact, in metasurfaces of finite size, the presence of boundaries inherently breaks the underlying symmetry of the lattice, leading to the discretization of photonic modes~\cite{chen22,ren22,bai25}, reduction of their $Q$ factors~\cite{hakala17,jin19,hoang25,hoekstra26}, and shifting of their resonance frequencies~\cite{zou04,zundel19,ustimenko24}. Although the temporal behavior of optical excitations in metasurfaces has been a subject of extensive research~\cite{zentgraf04,klein05,lalanne18,zhong20,kolkowski24,aigner25,pham26,wu26}, their possible nontrivial dynamics in the presence of metasurface boundaries remains largely unexplored.

\begin{figure}[h]
    \hspace{0pt}
    \centering
    \includegraphics[width=0.95\linewidth]{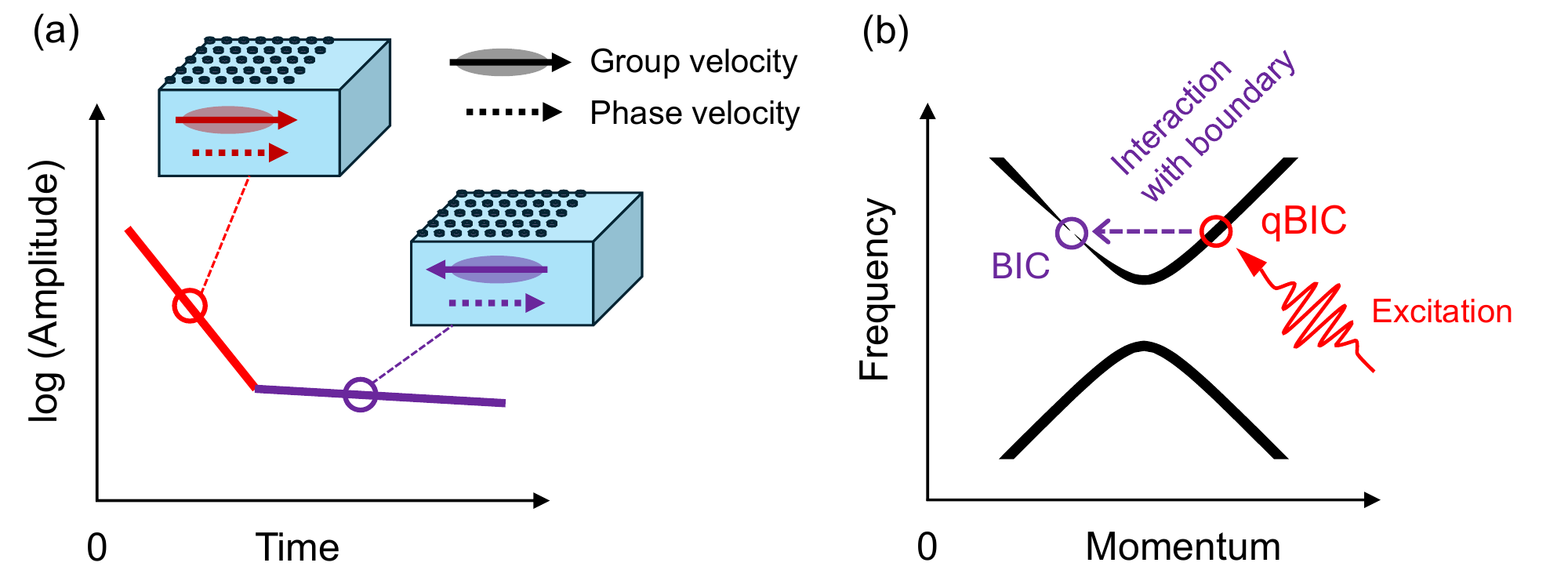}
    \caption{\textbf{Boundary-mediated qBIC-to-BIC transition}. \textbf{a}, Illustration of a two-step exponential decay of the excited field (red and violet lines) and its propagation across the metasurface. \textbf{b}, Illustration of the photonic band structure (black), showing the excitation of a qBIC (red) and its boundary-mediated transition to a BIC (violet). Upon the transition, the momentum (which determines the phase velocity) undergoes an abrupt shift but remains positive, while the slope of the band (which determines the group velocity) is reversed. At the same time, the $Q$ factor becomes much higher, corresponding to a much slower decay (violet line in \textbf{a}) and an extremely narrow spectral bandwidth (schematically shown in \textbf{b}).}\label{fig:1}
\end{figure}

Here, we experimentally demonstrate a type of qBIC excitations in which the frequency-domain picture of an infinitely extended metasurface breaks down. We build a nonlinear pump-probe imaging setup that provides resolution in time, frequency, and both the real and momentum space, allowing us to reveal the spatiotemporal dynamics of qBICs in a finite periodic metasurface made of a surface-patterned layer of gallium indium phosphide (GaInP). Due to its high refractive index and high transparency in the near-infrared spectral range, GaInP allows us to achieve efficient light confinement in high-$Q$ resonant modes. At the same time, we use its strong second-order nonlinearity ($|\chi^{(2)}|>200$ pm/V)~\cite{ueno97,shoji02,akin24} to realize the sum-frequency generation (SFG) of the pump and probe pulses. By recording the SFG signal as a function of the pump-probe delay, we track the spatiotemporal evolution of the excited modes, revealing the well-known simple dynamics that includes exponential decay of the modes~\cite{lalanne18} and their  beating~\cite{zentgraf04,klein05,faggiani17,avalos20,kolkowski24,wu26}. However, our experiments also reveal previously unreported spatiotemporal dynamics of qBICs at the metasurface boundaries. For qBICs excited at a small angle of incidence near the $\Gamma$ point, we observe a reversal of the qBIC propagation direction upon reflection from the boundary. In addition to the real-space observations, which directly show the spatiotemporal evolution of the excited fields, the reflection is clearly visible in momentum-space imaging as a change in the SFG emission angle. Furthermore, by investigating another type of qBICs at a larger angle of incidence near an off-$\Gamma$ band edge, we discover that the interaction with the boundary induces a transition from the qBIC to a nearby true BIC. In our experiments, this transition is evident from a significant slowdown in the exponential decay of the mode, as illustrated schematically in Fig.~\ref{fig:1}a, corresponding to a dramatic increase in the $Q$ factor (approximately from 2000 to 60000). The transition occurs between the qBIC and a BIC located near the same off-$\Gamma$ band edge, as illustrated in Fig.~\ref{fig:1}b. Although the group velocity of the BIC is opposite to that of the initially excited qBIC, its phase velocity is changed only slightly, retaining the same sign. We call it a true BIC despite the fact that our system is finite, and therefore, every excitation that we observe is in fact a combination of many discrete modes. However, due to the relatively large area of our metasurface (225$\times$225 $\upmu$m$^2$), the modes are very closely spaced in frequency and momentum. In terms of the local electromagnetic field distribution, each of the modes is almost identical to a perfectly decoupled BIC of an infinite system. Therefore, after excitation, they maintain a high degree of mutual coherence, which makes them behave like a single ultrahigh-$Q$ pulsed wave with theoretically unlimited lifetime. From this point of view, the observed boundary-mediated mode conversion is a momentary phenomenon, occurring only when the excited fields are concentrated near the metasurface boundary and vanishing when they propagate away from it.

In general, our results demonstrate that the interaction of qBICs with metasurface boundaries may involve nontrivial inter-mode coupling, which would be inaccessible in conventional frequency-domain studies. Monitoring such boundary-mediated qBIC-to-BIC transitions in time-resolved measurements is an effective route towards direct experimental characterization of BICs that are perfectly decoupled from the far-field.

\section*{Results}\label{results}

\subsection*{GaInP metasurface and its resonant modes}

\begin{figure}[hbt!]
    \centering
    \includegraphics[width=1\linewidth]{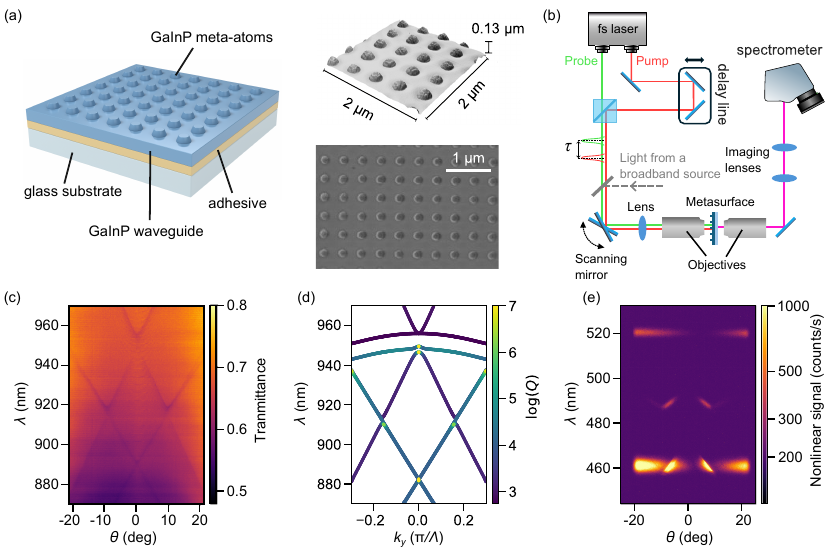}
    \caption{\textbf{Basic characteristics of the GaInP metasurface and its resonant modes.} \textbf{a}, On the left: illustration of the metasurface geometry, which consists of an epitaxial GaInP waveguide layer bonded to a glass substrate, with a periodic lattice of truncated conical meta-atoms on the top surface. In the illustration, the shape of the meta-atoms differs slightly from that of the real structures, in order to make the illustration more clear. On the right: atomic force microscope (AFM) image (top) and scanning electron microscope (SEM) image  of the metasurface (bottom). \textbf{b}, Simplified scheme of the experimental setup. The description is provided in \hyperref[methods]{Methods} and more details are given in \hyperref[suppl]{Supplementary Section~2} and \hyperref[suppl]{Supplementary Fig.~2}. \textbf{c}, Angle-resolved transmission spectrum of the metasurface (measured using TM-polarized broadband incoherent light), revealing its guided-mode resonances. \textbf{d}, Photonic band structure calculated using the eigenfrequency analysis in COMSOL Multiphysics (see \hyperref[methods]{Methods}). The analysis is done, assuming that the structure is infinite. The colors of the bands encode their $Q$ factors, revealing the locations of BICs and qBICs. The field profiles for some of the modes are presented in \hyperref[suppl]{Supplementary Section~3} and \hyperref[suppl]{Supplementary Fig.~3}. \textbf{e}, Angle-resolved spectrum of the nonlinear emission obtained using TM-polarized femtosecond pump and probe pulses, showing the second-harmonic generation (SHG) and sum-frequency generation (SFG) signals. The SFG signal (around 490 nm) and the SHG of the pump (around 460 nm) are enhanced by the resonant modes of the metasurface, as opposed to the SHG of the probe (around 520 nm). The pump-probe delay is adjusted such that the SFG signal comes solely from the resonant enhancement, without the off-resonant background. The full sequence of images at different time delays is compiled in \href{https://drive.google.com/file/d/1n4c3cqGAkYlogTqvExrmYKyjAW6FQRMk/view?usp=drive_link}{Supplementary Video~1}.}\label{fig:2}
\end{figure}

The studied metasurface is shown in Fig.~\ref{fig:2}a. It is fabricated by etching a 380 nm thick epitaxial GaInP layer (wafer-bonded to glass), leaving a 160 nm thick GaInP slab waveguide with GaInP meta-atoms on its surface. The meta-atoms are arranged in a square lattice with period $\Lambda$ = 450 nm, as revealed by the scanning electron microscope (SEM) image shown in Fig.~\ref{fig:2}a (bottom right). The atomic force microscope (AFM) image in Fig.~\ref{fig:2}a (top right) shows that the meta-atoms are cone-shaped, which is a result of the gradual shrinking and disappearance of the mask elements during the etching process (see \hyperref[methods]{Methods}). The total lateral size of the metasurface is 225$\times$225 $\upmu$m$^2$. The periodic lattice of meta-atoms is abruptly terminated at the metasurface boundaries, but the GaInP layer extends beyond them, as shown in \hyperref[suppl]{Supplementary Section~1} and \hyperref[suppl]{Supplementary Fig.~1}. 

Figure~\ref{fig:2}b illustrates a simplified scheme of the experimental setup that we use to measure the linear transmission and nonlinear emission of the metasurface in the time, frequency, real, and momentum space. During the transmission measurements, the metasurface is illuminated by a broadband incoherent light with varying incidence/transmission angle $\theta_{\text{in}}=\theta_{\text{out}}=\theta$ (see \hyperref[methods]{Methods}, \hyperref[suppl]{Supplementary Section~2} and \hyperref[suppl]{Supplementary Fig.~2}). The recorded spectra (see Fig.~\ref{fig:2}c) reveal the resonant modes of the metasurface. These modes are known as guided-mode resonances~\cite{wang93,quaranta18,huang23} and result from folding the guided modes of the slab into the light cone by their multiple scattering at the periodic lattice of meta-atoms~\cite{vaskin19}. Interaction with these modes reduces the power of the transmitted light, making them appear as dark lines in Fig.~\ref{fig:2}c. The presence of BICs and qBICs can be inferred from the vanishing linewidth of these modes near their intersections. The band structure revealed by the transmission measurements is in good agreement with that obtained in our numerical calculations (see Fig.~\ref{fig:2}d and \hyperref[methods]{Methods}). The simulated electric-field distributions of the modes are presented in \hyperref[suppl]{Supplementary Section~3} and \hyperref[suppl]{Supplementary Fig.~3}, showing that the modes of interest have a hybrid TE-TM polarization~\cite{kolkowski23}. In the experiments, we excite the modes using TM-polarized incident light.

\subsection*{Probing the resonant modes using nonlinear pump-probe measurements}

To achieve second-harmonic generation (SHG) and sum-frequency generation (SFG), we illuminate the metasurface with two combined femtosecond laser beams of different wavelengths. One of them, which we refer to as the pump, is set to have a wavelength about 920 nm. It is fine-tuned to coincide with the resonance wavelength of a selected metasurface mode. The second beam, called the probe, has a fixed wavelength of 1040 nm, at which the optical response of the metasurface is non-resonant. The nonlinear signal is measured as a function of $\theta$ and $\lambda$, like in the linear transmission measurements. Example results of the nonlinear SHG/SFG measurements are shown in Fig.~\ref{fig:2}e. The pump and probe pulses produce two independent SHG signals at around 460 and 520 nm, respectively, with the pump-induced SHG signal at 460 nm showing clear signatures of the resonant modes. The nonlinear signals vanish at normal incidence due to the symmetry of the $\chi^{(2)}$ tensor of GaInP (see \hyperref[suppl]{Supplementary Section~4}).

The central feature of Fig.~\ref{fig:2}e is the SFG signal at approximately 488 nm. To produce this signal, we adjusted the delay between the pump and probe pulses, using a delay line (see Fig.~\ref{fig:2}b), such that the probe pulses arrive roughly one picosecond later than the pump pulses, interacting only with the slowly decaying fields of the resonant modes excited by the pump. As a result, only the resonantly enhanced SFG signal is visible, without the off-resonant background that contributes to the SHG signal (this background would be present in the SFG signal if the pump and probe pulses were perfectly synchronized). The complete sequence of images recorded at different pump-probe delays is compiled in \href{https://drive.google.com/file/d/1n4c3cqGAkYlogTqvExrmYKyjAW6FQRMk/view?usp=drive_link}{Supplementary Video~1}.

\subsection*{Spatiotemporal dynamics of qBIC excitations: Reflection from the metasurface boundary}

\begin{figure}[hbt!]
    \centering
    \includegraphics[width=1\linewidth]{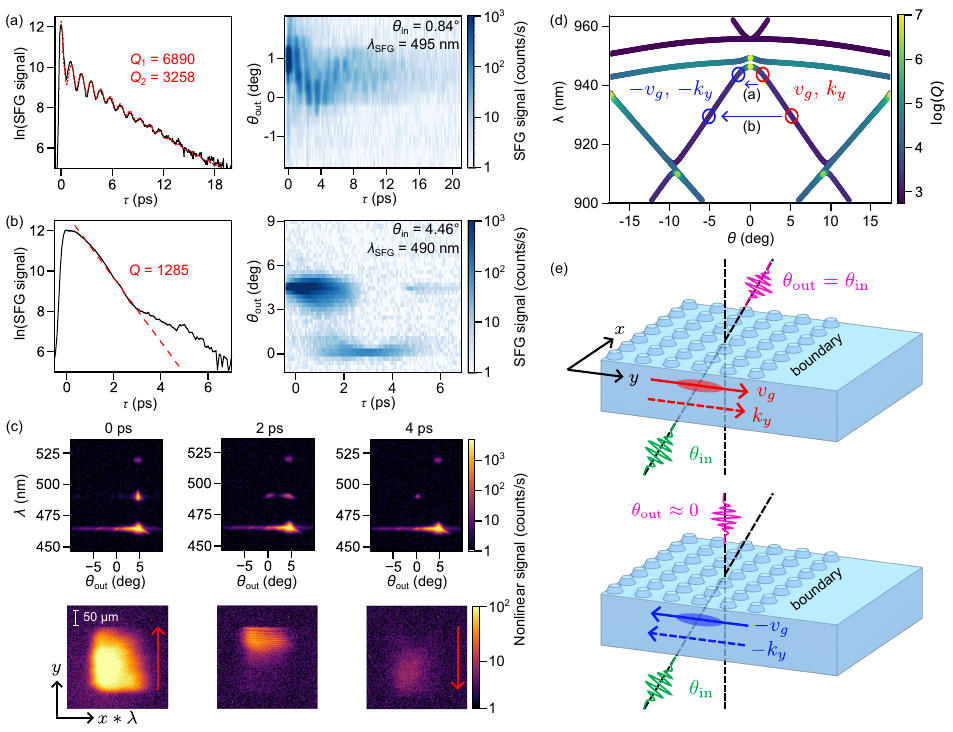}
    \caption{\textbf{Spatiotemporal dynamics of qBICs excited near the $\Gamma$ point.} \textbf{a} and \textbf{b}, SFG signal as a function of time delay $\tau$ measured for the incidence angle $\theta_{\text{in}}$ fixed at 0.84$^\circ$ (\textbf{a}) and 4.46$^\circ$ (\textbf{b}). The plots on the left show the natural logarithm of the integrated SFG signal (experimental data in black, theoretical fits in red), while the plots on the right show the SFG signal resolved in the emission angle $\theta_{\text{out}}$. \textbf{c}, An example sequence of images recorded at three different time delays (0, 2, and 4 ps) for $\theta_{\text{in}} = 4.46^\circ$ (under the same experimental settings as in \textbf{b}). The images in the top row show the SFG signal in the $\theta_{\text{out}}$-$\lambda$ parameter space. The bottom row shows the corresponding real-space SFG images (obtained by fully opening the spectrometer entrance slit; the distribution along $x$ is convolved with $\lambda$, allowing the SFG signal to be separated from the SHG signal). The propagation direction of the excited qBIC is marked with the red arrows. The full sequence of real-space images at different time delays is compiled in \href{https://drive.google.com/file/d/100xDTb8_Y-GgyEPpWKHigE28dOBzvYah/view?usp=drive_link}{Supplementary Video~5}, while the $\theta_{\text{out}}$-$\lambda$ images are animated in \href{https://drive.google.com/file/d/1hFrqe-LMD9zPsS-Z7iLgntKs6jIsZ0FH/view?usp=drive_link}{Supplementary Video~6}. \textbf{d}, Transitions of the qBIC excitations in the photonic band structure upon reflection from the metasurface boundary. \textbf{e}, Illustration of the qBIC momentum reversal and its effect on $\theta_{\text{out}}$.}\label{fig:3}
\end{figure}

Figure~\ref{fig:3} shows the results of time-resolved SFG measurements involving qBICs excitations near the $\Gamma$ point. To excite only specific modes, the angle of incidence ($\theta_{\text{in}}$) is fixed, and the pump wavelength is tuned to approximately match that of the qBICs (the spectral bandwidth of the pump is about 10 nm, overlapping with the narrow-band qBICs). Figure~\ref{fig:3}a and b shows the measured SFG signal (plots on the left) and its distribution over the emission angle ($\theta_{\text{out}}$, plots on the right) as functions of the pump-probe delay $\tau$, where $\tau=0$ corresponds to the maximum temporal overlap of the pump and probe pulses. At $\tau>0$, the probe pulses arrive at the metasurface later than the pump pulses, producing most of the SFG signal by interacting with the slowly decaying fields of the resonant modes excited by the pump pulses, as in Fig.~\ref{fig:2}e.

The results presented in Fig.~\ref{fig:3}a, obtained for $\theta_{\text{in}}=0.84^\circ$, show an example of beating between two simultaneously excited modes at slightly different frequencies (see Supplementary Videos~\href{https://drive.google.com/file/d/15tvrOp-RzVq-pgoawZU2V850FSlp7Q6x/view?usp=drive_link}{2}, \href{https://drive.google.com/file/d/1UojPoZWU_FrGLLe1S4LGxJJVOae51O8J/view?usp=drive_link}{3}, and \href{https://drive.google.com/file/d/17hIi1AKyztPxLzZ94w6-LDNWkGrg-NYP/view?usp=drive_link}{4}, and their discussion in \hyperref[suppl]{Supplementary Section~5}).
The SFG signal presented in  Fig.~\ref{fig:3}a is spectrally filtered to include only the contributions from the short-wavelength band edges hosting two $\Gamma$-point BICs in close spectral vicinity to each other (see Fig.~\ref{fig:2}d); the results for the long-wavelength band edge are shown in \hyperref[suppl]{Supplementary Section~6} (see \hyperref[suppl]{Supplementary Figs.~4 and 5}). We analyze the beating behavior in Fig.~\ref{fig:3}a by fitting the experimental decay curve in the left plot using a simple analytical model (see the final formulas in \hyperref[methods]{Methods} and their derivation in \hyperref[suppl]{Supplementary Section~4}). The fitting gives the $Q$ factor values equal to 6890 and 3258 for the two interfering modes. In contrast, the decay curve in the left plot of Fig.~\ref{fig:3}b, obtained at $\theta_{\text{in}}=4.46^\circ$, does not show any beating, but the decay rate changes abruptly at $\tau\approx$ 3 ps. Fitting the experimental curve in the range from 0.5 to 2.5 ps with a monoexponential function yields the $Q$ factor of 1285.

The plots on the right in Figs.~\ref{fig:3}a and b show that the SFG emission angle $\theta_{\text{out}}$ oscillates between $\theta_{\text{in}}$ and approximately 0$^\circ$, with the oscillation period on the order of 6$\pm$1~ps. To explain the origin of this oscillation, in Fig.~\ref{fig:3}c, we present a sequence of SFG images for $\theta_{\text{in}}=4.46^\circ$ (corresponding to the measurements presented in Fig.~\ref{fig:3}b), recorded at three different time delays (0, 2, and 4 ps). The SFG signal is resolved in $\lambda$ and $\theta_{\text{out}}$ (top row) and in the real space (bottom row, with spatial distribution along $x$ convolved with $\lambda$). The sequence shows that the excited qBIC is reflected from the metasurface boundary. This reflection is revealed even more clearly in \href{https://drive.google.com/file/d/100xDTb8_Y-GgyEPpWKHigE28dOBzvYah/view?usp=drive_link}{Supplementary Video~5} that compiles the real-space images for all the values of $\tau$ in this measurement. Initially, the qBIC propagates in the positive $y$ direction, as shown by the red arrow in the bottom left image of Fig.~\ref{fig:3}c, and the SFG signal is emitted at $\theta_{\text{out}}=\theta_{\text{in}}=4.46^\circ$. Upon reflection, the in-plane momentum ($k_y$) and the group velocity ($v_g$) are reversed, as illustrated in Fig.~\ref{fig:3}d, which corresponds to the reversed propagation of both the wavefronts and the intensity envelope. Since the probe pulses are incident with the same initial momentum, defined by $\theta_{\text{in}}$, the total in-plane momentum is almost fully canceled during the SFG process. More precisely, the SFG signal is emitted at an angle defined by $\sin{(\theta_{\text{out}})}=\sin{(\theta_{\text{in}})}(\lambda_{\text{pump}}-\lambda_{\text{probe}})/(\lambda_{\text{pump}}+\lambda_{\text{probe}})$ (see \hyperref[suppl]{Supplementary Section~4}). For $\lambda_{\text{pump}}$ = 930 nm and $\lambda_{\text{probe}}$ = 1040 nm, we obtain $\sin{(\theta_{\text{out}})}\approx-\sin{(\theta_{\text{in}})}/18$, leading to $\theta_{\text{out}}\approx$ 0$^\circ$, as illustrated in Fig.~\ref{fig:3}e. At $\tau$ = 2 ps, the SFG signal is emitted at both $\theta_{\text{in}}$ and 0$^\circ$, revealing the temporary coexistence of the forward- and counter-propagating excitations (see the middle image in the top row of Fig.~\ref{fig:3}c). At $\tau$ = 4 ps, the entire SFG signal is emitted at $\theta_{\text{out}}\approx 0^\circ$ and no SFG signal is observed at $\theta_{\text{out}}=\theta_{\text{in}}=4.46^\circ$ (see the right image in the top row of Fig.~\ref{fig:3}c), meaning that the entire qBIC field is reflected and propagates in the opposite direction (as indicated by the red arrow). This happens until the propagating field encounters the opposite boundary and is reflected again, giving rise to the SFG emission at the initial $\theta_{\text{out}}$ (see the right plot in Fig.~\ref{fig:3}b). Based on the simulated band structure, the phase and group velocities of the modes are estimated to be $v_{\mathrm{ph}} = \omega/k_y  \approx 11.25c$ and $v_{\mathrm{g}} = \partial \omega/\partial k_y \approx 0.27c$, where $c$ is the speed of light in vacuum. The estimated group velocity agrees well with the experimentally observed movement speed of the excited pulse in the real space. The evolution of the SFG emission angle is clearly visible in \href{https://drive.google.com/file/d/1hFrqe-LMD9zPsS-Z7iLgntKs6jIsZ0FH/view?usp=drive_link}{Supplementary Video~6}. Additional factors that may affect the observed temporal dynamics (such as the spatial overlap of the pump and probe fields) are discussed in \hyperref[suppl]{Supplementary Section~7.} Note that, in the examples shown in Fig.~\ref{fig:3}, the intrinsic $Q$ factors of the qBICs remain essentially unchanged, in contrast to the qBIC dynamics presented in the next section.

\subsection*{Boundary-mediated qBIC-to-BIC transition}

\begin{figure}[h]
    \hspace{0pt}
    \centering
    \includegraphics[width=1\linewidth]{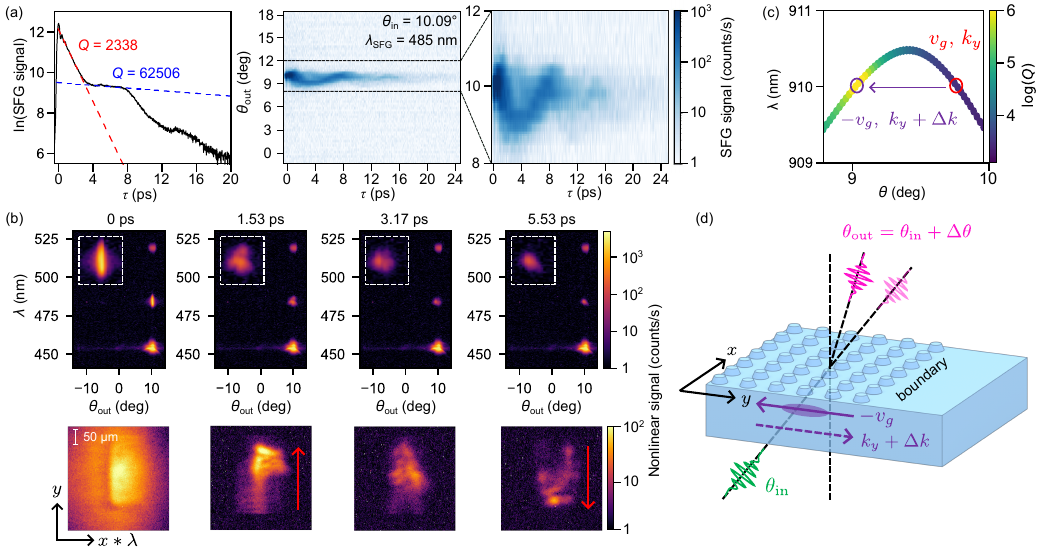}
    \caption{\textbf{Spatiotemporal dynamics of qBICs excited near an off-$\Gamma$ band edge.} \textbf{a}, Integrated SFG signal (on the left; experimental data in black, theoretical fits in red and blue) and its distribution over $\theta_{\text{out}}$ as a function of $\tau$ for $\theta_{\text{in}}$ fixed at 10.09$^\circ$. The absence of SFG signal at $\theta_{\text{out}}\approx 0^\circ$ indicates that, contrary to Fig.~\ref{fig:3}, no momentum reversal takes place. The transition is accompanied by a small shift $\Delta k$. The decay curve (left) shows a dramatic and abrupt slowdown at $\tau\approx$ 3~ps, which is a signature of the boundary-mediated qBIC-to-BIC transition. \textbf{b}, Sequence of SFG images resolved in $\lambda$ and $\theta_{\text{out}}$ (top row) and real space (bottom row), tracking the evolution of the excited fields and their far-field nonlinear emission during the boundary-mediated transition. The taken sequence of the $\lambda$-$\theta_{\text{out}}$ images form \href{https://drive.google.com/file/d/1353YiuZecgz4_O0xlOxvtTeFLtVHdiue/view?usp=drive_link}{Supplementary Video~7}, while the real-space images result in \href{https://drive.google.com/file/d/1gemvfnV6Pi8IrFCAQw65JPJYtFzb2WX6/view?usp=drive_link}{Supplementary Video~8}. \textbf{c}, Illustration of the photonic bands and the transition observed in \textbf{a} and \textbf{b}. \textbf{d}, Illustration of the effect of $\Delta k$ on $\theta_{\text{out}}$.}\label{fig:4}
\end{figure}

In the previous section, we have considered reflection of near-$\Gamma$ qBICs from the metasurface boundary. Here, we demonstrate a qualitatively different scenario. We excite a qBIC at a significantly larger $\theta_{\text{in}}$ near an off-$\Gamma$ band edge, which is formed by anticrossing between two accidentally intersecting bands. Figure~\ref{fig:4} shows the results of the SFG pump-probe measurements for this case, with $\theta_{\text{in}}$ set to 10.09$^\circ$. The evolution of $\theta_{\text{out}}$ in Fig.~\ref{fig:4}a (middle and right panels) differs significantly from that in Fig.~\ref{fig:3}b. Specifically, no SFG signal is observed at $\theta_{\text{out}}\approx 0^\circ$. Instead, $\theta_{\text{out}}$ oscillates between $10^\circ$ and $9^\circ$, indicating a small momentum change, without its complete reversal. This behavior is also clearly observed in the evolution of the $\lambda$-$\theta_{\text{out}}$ distribution of the SFG signal in \href{https://drive.google.com/file/d/1353YiuZecgz4_O0xlOxvtTeFLtVHdiue/view?usp=drive_link}{Supplementary Video~7}. Simultaneously, the decay curve in Fig.~\ref{fig:4}a (left panel) shows an abrupt reduction in the decay rate, corresponding to a dramatic increase in the $Q$ factor from 2338 to 62506, indicating that the excited qBIC undergoes a transition to an ultrahigh-$Q$ state. This unusual dynamics is highly repeatable and does not depend on the pump power, as demonstrated in \hyperref[suppl]{Supplementary Section~6} and \hyperref[suppl]{Supplementary Fig.~6}. Hence, it cannot be explained by a nonlinear change of the refractive index or absorption coefficient of the structure.

The real-space images in Fig.~\ref{fig:4}b and \href{https://drive.google.com/file/d/1gemvfnV6Pi8IrFCAQw65JPJYtFzb2WX6/view?usp=drive_link}{Supplementary Video~8} show that the transition occurs upon interaction of the propagating qBIC with the metasurface boundary. After the transition, the new ultrahigh-$Q$ mode seems to propagate in the opposite direction (see the bottom row in Fig.~\ref{fig:4}b), but the SFG signal is emitted at an angle close to $\theta_{\text{in}}$ (see the top row in Fig.~\ref{fig:4}b). The propagating Bloch mode appears to be significantly distorted, but its propagation along the vertical direction of the real-space images remains discernible. Furthermore, Supplementary Videos~\href{https://drive.google.com/file/d/1353YiuZecgz4_O0xlOxvtTeFLtVHdiue/view?usp=drive_link}{7} and \href{https://drive.google.com/file/d/1gemvfnV6Pi8IrFCAQw65JPJYtFzb2WX6/view?usp=drive_link}{8} show that an additional mode (near a longer-wavelength band edge) is initially excited together with the qBIC of interest. This additional mode propagates downward and, being a low-$Q$ bright mode, decays relatively fast. The results presented in Fig.~\ref{fig:4}a are spectrally filtered to remove the contribution of this extra mode to the SFG signal.

The mechanism of the transition observed in Fig.~\ref{fig:4}a and b is illustrated in Fig.~\ref{fig:4}c. The excited mode is converted to another mode with a reversed slope (i.e., reversed group velocity $v_g$) on the other side of the same off-$\Gamma$ band edge. The sign of $k_y$ remains unchanged, but the value of $k_y$ undergoes a small shift ($\Delta k$), which is experimentally observed as a shift in the SFG emission angle $\theta_{\text{out}}$ (from $\theta_{\text{in}}$ to $\theta_{\text{in}}+\Delta\theta$), as illustrated in Fig.~\ref{fig:4}d. The shift does not violate the momentum conservation, since the reflection is caused by an asymmetric change of the waveguide structure (the meta-atoms removed from the upper surface). The transfer occurs at a short-wavelength band edge that hosts high-$Q$ dark modes with suppressed radiation loss, including an ultrahigh-$Q$ accidental BIC. Our calculations show that the distribution of the $Q$ factor (encoded in the color of the band in Fig.~\ref{fig:4}c) is highly asymmetric with respect to the center of the band edge. Specifically, the BIC appears on one side of the band edge and has a nonzero group velocity, forming a propagating Bloch mode that is immune to out-of-plane radiation loss. This isolated BIC cannot be directly excited from the far-field. Instead, the incident pump pulses first excite a qBIC on the other side of the band edge, and the excited qBIC subsequently transfers its energy to the BIC mode upon reflection from the metasurface boundary. At $\tau\approx$ 7~ps, the field undergoes a transition back to the lower-$Q$ state due to reflection from the opposite boundary of the structure. 

An interesting observation is that, during the qBIC-to-BIC transition, the field is reflected into a mode that exhibits opposite signs of the phase and group velocities, a feature typical of media with a negative refractive index. For a wave entering a negative-index material, the group velocity stays positive, showing the direction of energy propagation. In our case, however, the phase velocity stays positive, while the group velocity becomes negative, showing the energy propagation direction in the reflected field. This is a rather unusual case of reflection-mediated energy transfer between two very different guided modes. 

Although the transition in Fig.~\ref{fig:4}a increases the $Q$ factor dramatically, the highest $Q$ factor that we observe ($\sim$60,000) is still about an order of magnitude lower than the highest observed $Q$ factors for BICs~\cite{jin19,chen22}. One of the possible reasons is the up-down asymmetry of the studied metasurface. In the case of off-$\Gamma$ BICs, breaking the up-down symmetry introduces radiative loss that renders the BICs imperfect~\cite{sadrieva17,yin20,bai25_}. Indeed, our metasurfaces are asymmetric in the up-down direction due to the presence of the substrate and the fact that the meta-atoms are located on the top surface of the GaInP layer. However, the same asymmetry is also present in our numerical model, which yields $Q$ factors of the order of 10$^6$ (see Fig.~\ref{fig:4}c). Therefore, it is more likely that the measured $Q$ factor is limited by losses due to material absorption and scattering by random defects rather than the up-down asymmetry. Furthermore, $Q$ factors of $\sim$10$^6$ are usually reported at  significantly longer wavelengths ($\sim$1.5 $\upmu$m), at which both the absorption and scattering losses are easier to avert.

\begin{figure}[h]
    \hspace{0pt}
    \centering
    \includegraphics[width=0.98\linewidth]{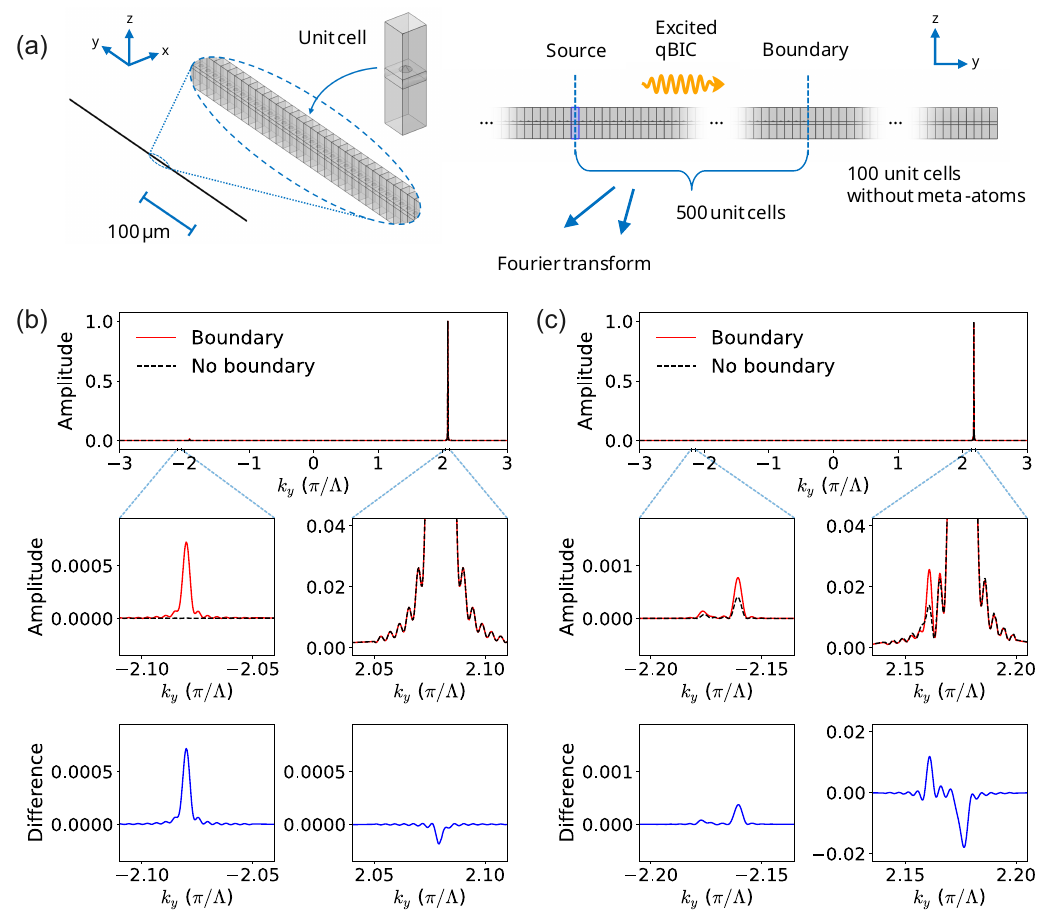}
    \caption{\textbf{Numerical simulations reproducing the experimentally observed behavior of the qBICs at the metasurface boundary.} \textbf{a}, Schematic of the COMSOL model -- a line of 800 unit cells, with one unit cell used as a light source, followed by 500 unit cells, in which the excited qBIC propagates towards the boundary, and 100 unit cells without meta-atoms after the boundary (planar GaInP waveguide). Additionally, the model contains 200 unit cells on the other side of the source unit cell. The unit cell geometry is the same as in the model used to obtain the results presented in Fig.~\ref{fig:2}d (except a few minor modifications; see \hyperref[methods]{Methods}). \textbf{b} and \textbf{c}, Normalized Fourier transform of the electric field inside the 500 unit cells between the source and the boundary for qBICs excited at 4.46$^\circ$ and 10.09$^\circ$, respectively. The plots in the top and middle row show the amplitudes obtained with and without the boundary (solid red and dashed black curves, respectively), while the plots in the bottom row show their difference (blue curves). For the qBIC excited at 4.46$^\circ$ (\textbf{b}), a small fraction of the propagating field is reflected from the boundary, which gives rise to a new peak with a reversed $k_y$. At 10.09$^\circ$ (\textbf{c}), a significantly larger fraction of the excited qBIC power is transferred to a mode at positive $k_y$ that is shifted compared to the initially excited mode, while the excitations at negative $k_y$ are much weaker. }\label{fig:5}
\end{figure}

\subsection*{Capturing the qBIC-BIC transition in numerical simulations}

Upon reflection from the metasurface boundary, the modes excited at large $\theta_{\text{in}}$ choose a transition pathway that is remarkably different from that of the modes excited close to the $\Gamma$ point. We reproduce this trend for qBICs excited at $\theta_{\text{in}}$ = 4.46$^\circ$ and 10.09$^\circ$ using a numerical model consisting of about 800 metasurface unit cells along the mode propagation direction (see Fig.~\ref{fig:5}a). In each simulation, we launch the mode of interest from one unit cell with a predefined in-plane momentum $k_y$ and allow the mode to propagate over 500 unit cells in the $+y$ direction towards the metasurface boundary. Next, we calculate the spatial Fourier transform of the electric field between the source and the boundary to find the $k_y$-distribution of the mode amplitudes. As a reference, we repeat the calculations without the boundary (i.e., with meta-atoms covering the whole surface of the waveguide). Figure~\ref{fig:5}b and c shows the calculated spatial spectra of the qBICs excited in the metasurface with and without the boundary at 4.46$^\circ$ and 10.09$^\circ$, respectively. In both cases, the main peak in the momentum space corresponds to the dominant component of the excited qBIC -- a guided mode propagating in the $+y$ direction (the fringes surrounding that peak are due to the Airy pattern resulting from Fourier-transforming the field in a finite-sized structure considered in the calculations). For the qBIC excited at 4.46$^\circ$, the presence of the boundary gives rise to another peak with reversed $k_y$, corresponding to the reflected mode (see the red curve in Fig.~\ref{fig:5}b, left panel in the second row). The difference between the amplitudes obtained with and without the boundary shows that the appearance of the new peak is associated with a slight decrease in the height of the main peak (see the blue curve in Fig.~\ref{fig:5}b, bottom panels). This indicates a power transfer to the counter-propagating mode. On the other hand, the qBIC excited at 10.09$^\circ$ produces a similar weak peak of the directly reflected mode at $-k_y$ (see Fig.~\ref{fig:5}c, middle left panel), but at the same time, a new, much stronger peak appears next to the main one associated with the original qBIC. Although its amplitude is still relatively small compared to the original qBIC, the power transfer to the new mode is obvious, especially when looking at the difference of the amplitudes obtained with and without the boundary (see the blue curve in Fig.~\ref{fig:5}c, bottom right panel). The difference in the positions of the two peaks along $k_y$ ($\Delta k \approx$ 0.015$\pi/\Lambda$) is of the same order as $\Delta k = 2\pi/\lambda_{\text{SFG}}(\operatorname{sin}\theta_{\text{out}}-\operatorname{sin}\theta_{\text{in}})\approx$ 0.03$\pi/\Lambda$ observed in the experiments. A direct reflection of the new peak at the second boundary is observed as well, at negative $k_y$ of about $-2.16\pi/\Lambda$ (see Fig.~\ref{fig:5}c, middle left and bottom left panels). Its amplitude is clearly higher than that of the direct reflection of the main peak observed at $k_y=-2.175\pi/\Lambda$. Note that some coupling to the new mode occurs also in the absence of the metasurface boundary (see Fig.~\ref{fig:5}c, dashed black curves), which is an artifact resulting from the imperfect implementation of the scattering boundary conditions at the external boundaries of the model (the scattering boundary condition in COMSOL is designed to prevent backreflection of freely propagating waves rather than guided waves or Bloch modes, for which it is less effective). The reflection by the actual metasurface boundary is clearly more pronounced than the reflection from the model boundary (see Fig.~\ref{fig:5}c, solid red curves).

\section*{Discussion}\label{discussion}

The fact that BICs are decoupled from free-space radiation has been one of the major bottlenecks in their experimental exploration, both in fundamental research and in applications. The widely adopted approach to convert isolated BICs into accessible qBICs by introducing structural asymmetry~\cite{koshelev18,overvig20} results in an inherent trade-off between their $Q$ factors and excitation efficiency. Other strategies involve the use of near-field nanoprobes~\cite{dong22,ter23,ji25,holme26}, grating couplers~\cite{yu19,yu21,wang22,fan24}, or reaching the so-called critical coupling condition~\cite{schiattarella24} at which a lower-$Q$ bright mode is excited to transfer its energy to a higher-$Q$ dark mode. However, all these approaches are reciprocal, allowing the field to couple back to the leaky bright mode, which reduces the $Q$ factor of the targeted dark mode. Alternatively, a qBIC can be transformed into a BIC dynamically, e.g., through a refractive-index modulation~\cite{shafirin22,aigner25,crotti25}, to leave the mode decoupled from the far-field after its excitation. However, this approach requires a high-intensity excitation field and a material with high optical nonlinearity. 

The boundary-mediated mode coupling demonstrated in this work can be considered as an attractive route towards accessing BICs from the far-field. The boundary acts as a surface defect that breaks the symmetry of the metasurface, allowing its Bloch modes to mix with each other. Since the boundary is effectively an asymmetric point-like defect, the mixing covers a wide range in the momentum space. Although the coupling efficiency is in this case relatively low, the momentum conservation condition is greatly relaxed. Furthermore, after the qBIC-to-BIC transition, the BIC propagates away from the boundary and cannot couple back to the qBIC until it encounters the opposite boundary. This means that, by placing the other boundary sufficiently far away, the BIC can be sustained for an arbitrarily long time, avoiding the reciprocal leakage pathway. This approach relies mainly on the propagation of the modes and their location in the photonic band structure. Since it does not critically depend on specific material properties or geometrical parameters, and does not require additional coupling elements, it enables access to  BIC modes across different materials and metasurface platforms. In this context, it would be interesting to engineer the boundary to optimize the efficiency of the qBIC-to-BIC transition. This could be done, e.g., by adjusting the lattice period near the boundary to turn it into a Bragg reflector~\cite{chen22}. Once a true BIC is efficiently excited, it can be used for ultrasensitive optical detection or fed into an integrated photonic circuit for highly coherent optical information processing.

The boundary-mediated transitions considered in this work are not easily detectable using conventional frequency-domain experimental techniques without temporal resolution. This is because the amplitudes of the fields after reflection-mediated mode conversion are usually much lower than the amplitudes of the fields excited directly by the pump. Hence, the transition to another mode may be completely invisible in time-averaged intensity measurements, dominated by the high-intensity signal from the initially excited modes. This highlights the importance of time-resolved studies for the in-depth investigation and understanding of the collective high-$Q$ resonant excitations (such as BICs and qBICs) in finite-sized nonlocal metasurfaces. Furthermore, although our experimental and numerical results clearly demonstrate a qBIC-to-BIC transition, it is still not perfectly clear why this nontrivial transition dominates over simple reflection at large angles of incidence. Presumably, this happens because of the asymmetry of the reflecting boundary. Indeed, if upon reflection, the mode undergoes different phase shifts in its upper and lower parts, its energy can be transferred more to a different mode than to the same mode. Other   explanations may involve a competition between different transition pathways. Investigating into the possible mode-transition mechanisms is an exciting direction for the future research on this topic. 

\section*{Methods}\label{methods}

\subsection*{Fabrication of the GaInP metasurface}

A 380 nm thick GaInP layer was epitaxially grown on a GaAs wafer by metalorganic vapor-phase epitaxy (MOVPE). The layer was then transferred onto a glass substrate by adhesive wafer bonding, followed by selective wet etching to remove the GaAs substrate. A 200 nm thick poly(methyl methacrylate) (PMMA) layer was subsequently spin-coated onto the GaInP surface and patterned by electron-beam lithography. After development in a 1:3 MIBK:IPA solution, a 50 nm thick Al$_2$O$_3$ layer was deposited by electron-beam evaporation. Parts of the Al$_2$O$_3$ layer deposited on PMMA were removed via lift-off in acetone for 4 h without ultrasonic agitation or heating to avoid degradation of the adhesive layer. The resulting Al$_2$O$_3$ pattern was used as an etching mask for the inductively coupled plasma reactive ion etching (ICP-RIE) of the GaInP layer. During etching, the Al$_2$O$_3$ mask was gradually etched as well, resulting in GaInP meta-atoms in the form of cones/tapered pillars. The fabricated metasurface was characterized using scanning electron microscopy (SEM) and atomic force microscopy (AFM) (see \hyperref[suppl]{Supplementary Fig.~1}). 

\subsection*{GaInP surface quality}

The analysis of the AFM data gives a root-mean-square surface roughness of 0.46 nm on the flat GaInP surface in between the meta-atoms. Such a low roughness can be attributed to the extremely high quality of the epitaxial GaInP layer before patterning, as well as carefully optimized ICP-RIE conditions, especially the relatively slow etch rate. The high surface quality is important for suppressing the scattering loss and enabling ultrahigh-$Q$ resonances. Although the meta-atoms exhibit larger roughness, its contribution to the loss is limited because the high-$Q$ modes are predominantly confined within the underlying waveguide layer.

\subsection*{Nonlinear pump-probe measurements}

The simplified scheme of the setup is shown in Fig.~\ref{fig:2}b. As the pump, we used the wavelength-tunable pulsed laser beam at 885--950 nm from a dual-output femtosecond laser, while the fixed-wavelength beam at 1040 nm served as the probe. The probe pulses are delivered at the laser output a few nanoseconds later than the pump pulses. Therefore, the optical path of the pump was extended (see Fig.~\ref{fig:2}b), allowing the probe pulses to catch up. After passing through a delay line, the pump was combined with the probe, and the resulting beam was reflected from an angle-tunable mirror and focused in the back focal plane of an objective (20$\times$, NA = 0.45). This configuration allowed us to illuminate the metasurface with a collimated beam at a controlled angle of incidence ($\theta_{\text{in}}$). Both the pump and probe pulses were linearly TM-polarized. The nonlinear emission was collected by another objective, spectrally filtered, and recorded using an imaging spectrometer equipped with a sCMOS camera. For the momentum-space imaging, we collected the signal using a high-NA objective (63$\times$, NA = 0.95), projecting its back focal plane on the spectrometer entrance slit, resolving $\theta_{\text{out}}$ and $\lambda$ along the vertical and horizontal directions of the camera sensor, respectively. For the real-space imaging, we used a low-NA objective (10$\times$, NA = 0.25), projecting the real-space image on the fully opened slit. The real-space images were obtained through the spectrometer grating encoding the spectral information along the horizontal axis of the images. As a result, the SFG and SHG images of the same metasurface were projected in different areas of the camera sensor, separating the SFG signal without the need for using a bandpass filter. Recording the SFG as a function of the pump-probe delay ($\tau$) allowed us to track the temporal dynamics of the optical fields excited in the metasurface by the pump beam. More details about the setup are provided in \hyperref[suppl]{Supplementary Section~2} and \hyperref[suppl]{Supplementary Fig.~2}.

\subsection*{Linear transmission measurements}

We used the same setup to perform basic angle-resolved transmission spectroscopy measurements by replacing the pump and probe beams with a TM-polarized collimated light from a broadband incoherent source (a quartz tungsten-halogen lamp). During the transmission measurements, the incidence/transmission angle ($\theta_{\text{in}}$ = $\theta_{\text{out}}$) was rapidly scanned and subsequently resolved along the imaging axis of the spectrometer via back-focal-plane imaging of the light collected behind the metasurface by the second high-NA objective.

\subsection*{Numerical simulations}

We calculated the photonic band structure of the metasurface using the eigenfrequency analysis in the commercial finite-element-method software COMSOL Multiphysics. We built a three-dimensional model consisting of a single unit cell of the metasurface, with Floquet-type periodic boundary conditions applied along the $x$ and $y$ directions, setting $k_x=0$ and $k_y$ corresponding to a specific angle of incidence $\theta_{\text{in}}$. The model geometry was terminated in the $z$ direction by a perfectly matched layer (PML) and a zero-field scattering boundary condition. The model geometry contained a 162-nm-thick GaInP layer on a dielectric substrate, with tapered GaInP pillars on its top surface (see \hyperref[suppl]{Supplementary Fig.~3}). The pillars had a bottom diameter of 200 nm, a top diameter of 10 nm, and a height of 70 nm, replicating the true shape of the meta-atoms revealed by AFM. The optical constants of GaInP were based on~\cite{schubert95,polyanskiy2024}. The dielectric substrate had a refractive index of 1.51--1.52, corresponding to that of the adhesive used for wafer bonding. The adhesive layer had a thickness on the order of 1 $\upmu$m, and its refractive index was almost identical to that of the glass substrate (Schott borofloat$^{\text{\textregistered}}$ 33). Therefore, we did not consider the glass substrate in the model.

To simulate the propagation of the excited qBICs and their interaction with the boundary (see Fig.~\ref{fig:5}), we used the same unit cell geometry, except for removing the PML and simplifying the shape of the meta-atoms into sharp cones. In this case, the model consisted of a line of $\sim$800 unit cells connected along the $y$ direction. We kept the Floquet periodic boundary condition along $x$ (with $k_x=0$) and set the scattering boundary condition with zero field at other boundaries of the model (on the top and bottom and on both ends along $y$). Each simulation consisted of three steps: (1) finding the eigenmode inside one unit cell with predefined $k_y$ (corresponding to $\theta_{\text{in}}$ equal to 4.46$^\circ$ or 10.09$^\circ$), (2) using the obtained eigenfield to excite the propagating mode in the full-wave frequency-domain scattering simulation with the model geometry including all of the 800 unit cells, and (3) calculating the spatial Fourier transform of the electric field inside the 500 unit cells between the source and the metasurface boundary to obtain the distribution of the mode amplitudes across $k_y$. To reveal the effect of the metasurface boundary, we performed reference simulations using exactly the same model but without terminating the metasurface at the boundary (i.e., with meta-atoms covering the whole surface of the waveguide).

\subsection*{Time dependence of the SFG signal}

In most cases, the dependence of the measured SFG signal on the pump-probe delay time $\tau$ was fitted within a certain range of $\tau$ using an exponential function:
\begin{equation}\label{eq:exp_1}
I_{\text{SFG}}(\tau)= A e^{-\tau/T}+C,
\end{equation}
where $I_{\text{SFG}}(\tau)$ is the measured SFG intensity, $\sqrt{A}$ is a constant proportional to the electric-field amplitude of the mode, $T$ is its characteristic decay time, and $C$ is a constant background. Then, the $Q$ factor was calculated as
\begin{equation}
Q=\omega T.
\end{equation}
The decay curve exhibiting a beat pattern in Fig.~\ref{fig:3}a was fitted by
\begin{multline}\label{eq:exp_2}
I_{\text{SFG}}(\tau)=A_1 e^{-\tau/T_1}+A_2 e^{-\tau/T_2}+2\sqrt{A_1 A_2}e^{-\tau\left(1/T_1 + 1/T_2\right)/2}\cos{(\Delta\omega \tau+\Delta\phi)}\\
+A_0 e^{-\tau^2/(2\sigma^2)}+C,\qquad
\end{multline}
where $\Delta\omega=\omega_2-\omega_1$ is the difference between the frequencies of the two modes and $\Delta\phi=\phi_2-\phi_1$ is the mode phase difference. The function includes an off-resonant contribution $A_0 e^{-t^2/(2\sigma^2)}$ equivalent to the cross-correlation of the pump and probe pulses, with $\sigma$ depending on the pulse durations. A theoretical description of the SFG process, including the derivation of Eqs.~(\ref{eq:exp_1}) and (\ref{eq:exp_2}), is provided in \hyperref[suppl]{Supplementary Section~4}.

\section*{Data availability}
All the source data supporting the findings of this study are available
within a dataset stored on the public repository Fairdata at DOI: \href{https://doi.org/10.23729/fd-4c034649-9f1e-3466-8068-a8ddb64df89b}{https://doi.org/10.23729/fd-4c034649-9f1e-3466-8068-a8ddb64df89b}. 

\section*{Code availability}
All the code used to produce the figures presenting experimental data supporting the findings of this study are available
within a dataset stored on the public repository Fairdata at DOI: \href{https://doi.org/10.23729/fd-4c034649-9f1e-3466-8068-a8ddb64df89b}{https://doi.org/10.23729/fd-4c034649-9f1e-3466-8068-a8ddb64df89b}.

\bibliography{lib}

\section*{Acknowledgements}

The authors acknowledge the provision of facilities and technical support by Aalto University OtaNano – Nanofabrication Centre for sample fabrication. For computational resources, the authors acknowledge the Aalto University School of Science “Science-IT” project and CSC – IT Center for Science, Finland.

\section*{Funding}

The authors acknowledge support of the Research Council of Finland (Grants No. 347449, 353758 and 368485) and the Research Council of Finland Flagship Programme, Photonics Research and Innovation (PREIN), decision number 346529. TS acknowledges Jenny and Antti Wihuri Foundation for their postdoctoral research grant. RK has received funding from the European Union’s Horizon Europe programme for research and innovation under the Marie Skłodowska-Curie Grant Agreement No.~101060306 (NExIA). 

\section*{Author contributions}

HB designed and fabricated the samples, conducted the experiments and numerical simulations, analyzed and interpreted the results, created Figures \ref{fig:2}, \ref{fig:3}, \ref{fig:4} and all of the supplementary figures and videos, and wrote the initial draft of the manuscript. TS contributed to the development of the experimental setup and the experiments, including preparation of Supplementary Figure S2. SAS and JCAM contributed to the sample fabrication and the development of fabrication procedures under the supervision of JO and ZS. RK developed the main concepts, acquired funding, designed and built the main part of the experimental setup, created Figures \ref{fig:1} and \ref{fig:5}, and contributed to the sample fabrication, theoretical analysis, and interpretation of the results. AS and RK jointly shaped the final version of the manuscript and supervised the project.

\section*{Competing interests}
The authors declare no competing interest.

\section*{Supplementary Information}

\subsection*{Supplementary Sections 1--7, Supplementary Figures 1--6}\label{suppl}

\section*{Supplementary Videos}

\subsection*{\href{https://drive.google.com/file/d/1n4c3cqGAkYlogTqvExrmYKyjAW6FQRMk/view?usp=drive_link}{Supplementary Video~1}}

Animation of the angle-resolved spectra of the nonlinear emission with rapidly scanned angle of incidence ($\theta_{\text{in}}$) (the same type of measurements as in Fig.~\ref{fig:2}e) as a function of the pump-probe delay ($\tau$). The video shows the constant signals due to the SHG of the pump and probe (at 460 and 520 nm, respectively) and the SFG signal (at $\lambda\approx$ 488 nm) enhanced by guided-mode resonances of the metasurface, revealing their slow exponential decay.

\subsection*{Supplementary Videos~2, 3, 5, 8, and 9}

Supplementary Videos~2, 3, 5, 8, and 9 show the real-space images of the nonlinear emission from the metasurface, animated as a function of $\tau$. The videos are composed of full frames recorded by the spectrometer camera, showing the real-space images projected on the fully opened spectrometer entrance slit. The horizontal axis encodes not only spatial, but also spectral information, separating the SHG emission (on the sides) from the SFG signal (in the middle).

\subsubsection*{\href{https://drive.google.com/file/d/15tvrOp-RzVq-pgoawZU2V850FSlp7Q6x/view?usp=drive_link}{Supplementary Video~2}}

Animation of the real-space images recorded at $\theta_{\text{in}}=0.84^\circ$. The video reveals complex spatiotemporal evolution of optical fields resulting from interference of several simultaneously excited high-$Q$ modes, which is partially related to the beating behavior observed in Fig.~\ref{fig:3}a.

\subsubsection*{\href{https://drive.google.com/file/d/1UojPoZWU_FrGLLe1S4LGxJJVOae51O8J/view?usp=drive_link}{Supplementary Video~3}}

The same as in Supplementary Video~2, but recorded with a high-NA objective (with higher magnification) and using a slightly focused pump beam. The video shows that the modes of different frequencies, corresponding to qBICs near different band edges, propagate in the opposite vertical directions after excitation. A fraction of the upward-propagating fields reverses its propagation direction after about 1.6 ps. 

\subsubsection*{\href{https://drive.google.com/file/d/100xDTb8_Y-GgyEPpWKHigE28dOBzvYah/view?usp=drive_link}{Supplementary Video~5}}

Animation of the real-space images recorded at $\theta_{\text{in}}=4.46^\circ$, corresponding to the decay curve in Fig.~\ref{fig:3}b and the images in the bottom row of Fig.~\ref{fig:3}c. The video shows the upward propagation of the excited fields and their reflection from the metasurface boundary. After 8--9 ps, a small fraction of the fields reflected from the neighboring metasurface (near the top edge of the image) returns to the probed metasurface area.

\subsubsection*{\href{https://drive.google.com/file/d/1gemvfnV6Pi8IrFCAQw65JPJYtFzb2WX6/view?usp=drive_link}{Supplementary Video~8}}

Animation of the real-space images recorded at $\theta_{\text{in}}=10.09^\circ$ (corresponding to Fig.~\ref{fig:4}a and b), showing the transition of the excited qBIC into a BIC upon reflection from the metasurface boundary. The wavefronts of the BIC fields undergo significant distortions, but their downward propagation after the first reflection is clearly visible.

\subsubsection*{\href{https://drive.google.com/file/d/19j8dtX3jrDV_IvF9TaDRStHC7CUgXdIY/view?usp=drive_link}{Supplementary Video~9}}

Animation of the real-space images recorded at $\theta_{\text{in}}$ = 12.65$^\circ$, showing a simple scenario in which the excited qBIC escapes from the metasurface and only a small fraction of its fields is reflected from the boundary.

\subsection*{Supplementary Videos~4, 6, and 7}

Supplementary Videos~4, 6, and 7 show the nonlinear signal (both SFG and SHG) resolved in the emission angle ($\theta_{\text{out}}$, horizontal axis) and emission wavelength ($\lambda$, vertical axis), animated as a function of $\tau$. Supplementary Video~4 corresponds to the real-space Supplementary Videos~2 and 3, while Supplementary Videos~6 and 7 to the real-space Supplementary Videos~5 and 8, respectively, being consistent with the plots in the upper rows of Figs.~\ref{fig:3}c and \ref{fig:4}b. 

\subsubsection*{\href{https://drive.google.com/file/d/17hIi1AKyztPxLzZ94w6-LDNWkGrg-NYP/view?usp=drive_link}{Supplementary Video~4}}

Animation of the $\theta_{\text{out}}$-$\lambda$ distribution of the SFG signal for the same case as in Supplementary Videos~2 and 3 ($\theta_{\text{in}}=0.84^\circ$; see Fig.~\ref{fig:3}a and Supplementary Section~5). The video shows excitation of at least two modes at different frequencies. The longer-wavelength mode decays quickly. The shorter-wavelength mode turns out to consist of two modes producing a beat pattern. In addition, $\theta_{\text{out}}$ changes from $0.84^\circ$ to $\sim$0$^\circ$, indicating a momentum reversal upon reflection of the modes from the metasurface boundary. 

\subsubsection*{\href{https://drive.google.com/file/d/1hFrqe-LMD9zPsS-Z7iLgntKs6jIsZ0FH/view?usp=drive_link}{Supplementary Video~6}}

Animation of the $\theta_{\text{out}}$-$\lambda$ distribution of the SFG signal for the same case as in Supplementary Video~5 ($\theta_{\text{in}}=4.46^\circ$; Fig.~\ref{fig:3}b and c). The video shows the change of $\theta_{\text{out}}$ from $4.46^\circ$ to $\sim$0$^\circ$, corresponding to a momentum reversal upon reflection of the propagating qBIC from the metasurface boundary.

\subsubsection*{\href{https://drive.google.com/file/d/1353YiuZecgz4_O0xlOxvtTeFLtVHdiue/view?usp=drive_link}{Supplementary Video~7}}

Animation of the $\theta_{\text{out}}$-$\lambda$ distribution of the nonlinear signal for the same case as in Supplementary Video~8 ($\theta_{\text{in}}=10.09^\circ$; Fig.~\ref{fig:4}a and b). The video shows the change of $\theta_{\text{out}}$ from $10.09^\circ$ to $\sim$9$^\circ$, corresponding to a small momentum shift without its complete reversal, revealing the transition from qBIC to BIC near the same off-$\Gamma$ band edge upon reflection from the metasurface boundary.

\end{document}


\title{Supplementary information for ``Observation of transitions between quasi-bound and true bound states in the continuum at a metasurface boundary''}

\author{Huayu Bai}
    \affiliation{Department of Applied Physics, Aalto University, P.O.Box 13500, FI-00076 Aalto, Finland}
\author{Timo Stolt}
    \affiliation{Department of Applied Physics, Aalto University, P.O.Box 13500, FI-00076 Aalto, Finland}
\author{Seyed Ahmad Shahahmadi}
    \affiliation{Engineered Nanosystems Group, Aalto University, P.O.Box 13500, FI-00076 Aalto, Finland}
\author{Juan C. Arias-Muñoz}
    \affiliation{Department of Electronics and Nanoengineering, Aalto University, P.O.Box 13500, FI-00076 Aalto, Finland}
\author{Zhipei Sun}
    \affiliation{Department of Electronics and Nanoengineering, Aalto University, P.O.Box 13500, FI-00076 Aalto, Finland}
\author{Jani Oksanen}
    \affiliation{Engineered Nanosystems Group, Aalto University, P.O.Box 13500, FI-00076 Aalto, Finland}
\author{Andriy Shevchenko\footnote[1]{Corresponding author: andriy.shevchenko@aalto.fi}}
    \affiliation{Department of Applied Physics, Aalto University, P.O.Box 13500, FI-00076 Aalto, Finland}
\author{Radoslaw Kolkowski\footnote[2]{Corresponding author: radoslaw.kolkowski@aalto.fi}} 
    \affiliation{Department of Applied Physics, Aalto University, P.O.Box 13500, FI-00076 Aalto, Finland}

\maketitle

\tableofcontents

\newpage 

\section{AFM and SEM images of the metasurface boundary}\label{sec:s1}

\begin{figure*}[h!]
    \centering
    \includegraphics[trim={9mm 35mm 9mm 15mm}, clip, width=0.9\textwidth]{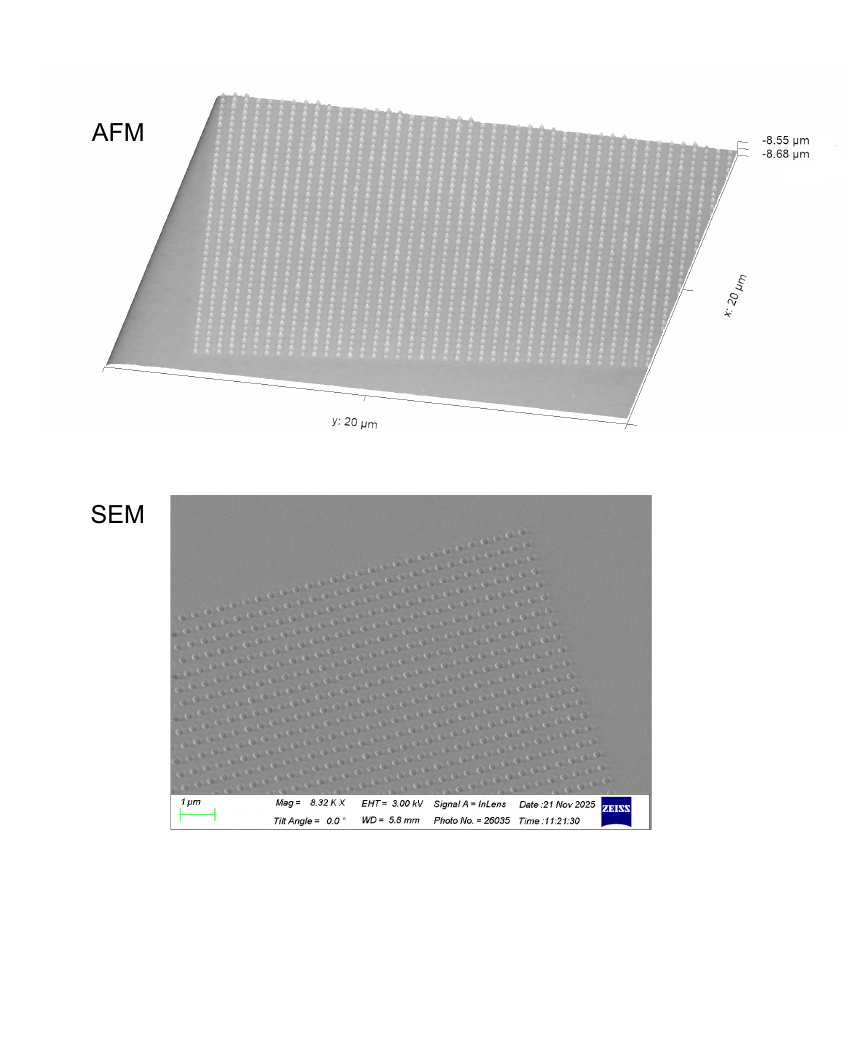}
    \caption{\textbf{Images of the metasurface boundaries} near one of the metasurface corners: AFM image (top) and SEM image (bottom).}
    \label{SIfig:1}
\end{figure*}

Figure~\ref{SIfig:1} shows the atomic force microscope (AFM) and scanning electron microscope (SEM) images of the metasurface boundaries near one of its corners. The boundaries are defined by the abrupt termination of the periodic array of the meta-atoms. The underlying GaInP waveguide layer and the substrate extend continuously beyond the boundaries.

\section{Details of the experimental setup}\label{sec:s2}

\begin{figure*}[h!]
    \centering
    \includegraphics[trim={0mm 2mm 0mm 0mm}, clip, width=\textwidth]{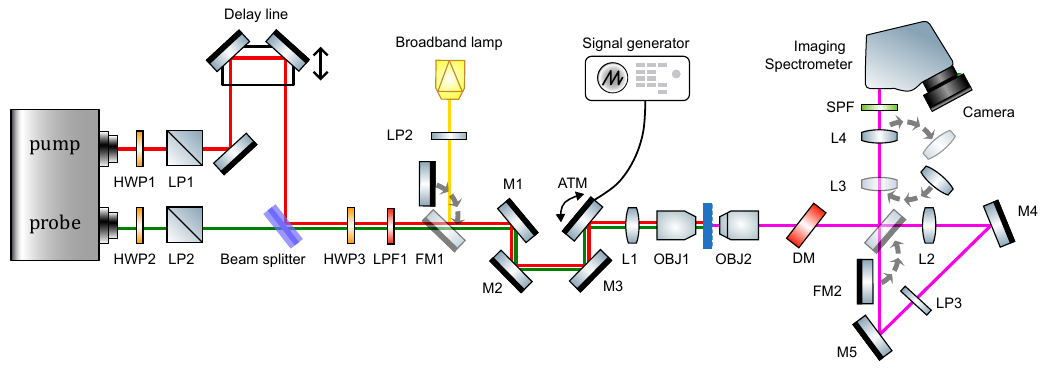}
    \caption{\textbf{Detailed scheme of the experimental setup}. HWP - half-wave plate, LP - linear polarizer, LPF - long-pass filter, M - mirror, FM - flip mirror, ATM - angle-tunable mirror, L - lens, OBJ - microscope objective, DM - dichroic mirror, SPF - short-pass filter.}
    \label{SIfig:2}
\end{figure*}

To study the spatiotemporal dynamics of qBIC excitations, we developed a nonlinear imaging setup providing resolution in time, frequency, incidence/emission angle (momentum space), and real space. The detailed scheme of the setup is shown in Fig.~\ref{SIfig:2} (see also Supplementary References~\cite{stolt26,kolkowski26,bai26}). As the light source, we use a dual-output femtosecond laser system (Spectra Physics, InSight DS+) with pulse duration of about 100 fs (for the pump) and 250 fs (for the probe), repetition rate of 80 MHz, and average power from a few tens to a few hundred milliwatts. As the pump, we use the tunable output, with the wavelengths in the range of 885--950 nm (out of the full tuning range of 680--1300 nm), while the fixed-wavelength output at 1040 nm is used as the probe.

The powers of the pump and probe beams are independently controlled using half-wave plates (HWP) and linear polarizers (LP). The pump beam is directed through a motorized delay line (Newport, DL325) to control the temporal delay between the pump and probe pulses. After passing through the delay line, the pump beam is combined with the probe beam using a plate beam splitter. The combined pump and probe pulses have the same linear polarization, with the polarization angle controlled by another HWP. The beam is additionally filtered by a long-pass filter (LPF) to remove unwanted short-wavelength radiation. Next, the beam is reflected from an angle-tunable mirror (ATM). Some of the experimental results presented in the article were obtained using a 1D galvo mirror (Thorlabs) controlled by a signal generator. This mirror was later replaced by a computer-controlled 2D steering mirror (Optotune). In both cases, the vertical tilt angle of the mirror is controlled electronically. It determines the angle of incidence $\theta_{\text{in}}$ on the metasurface. This is achieved by focusing the beam through an aspheric lens ($f$ = 50 mm) onto the back focal plane of the first objective (OBJ1, OptoSigma PAL-20-NIR-HR-LC00, magnification 20$\times$, numerical aperture NA = 0.45). When the focus is moved across the back focal plane, the angle of incidence changes, but the beam incident on the metasurface remains collimated and illuminates the same area of the sample. In our experiments, the incident beam is linearly TM-polarized and illuminates the metasurface through the glass substrate.

The metasurface is mounted on a manual translation stage combined with a goniometer and positioned in the common front focal plane of OBJ1 and OBJ2. The nonlinear signal emitted from the metasurface is collected by the second objective (OBJ2). After passing through the imaging lenses and spectral filters rejecting the pump and probe wavelengths, the signal is directed to an imaging spectrometer (HORIBA, iHR320) equipped with an sCMOS camera (Hamamatsu, ORCA-Quest). The imaging optics can be configured either for the momentum-space or for the real-space imaging. In the case of momentum-space imaging, we use a high-NA objective (Zeiss N-Achroplan 63$\times$, NA = 0.95) to collect the signal. The back focal plane of the objective is projected on the entrance slit of the spectrometer, mapping the angular distribution of the emitted light along the vertical direction (parallel to the plane of incidence) and its spectral composition by dispersing the signal along the horizontal direction with the spectrometer's grating, hence achieving simultaneous wavelength-momentum resolution. 

To perform the real-space imaging, we flip the related lenses and mirrors in the imaging path and fully open the entrance slit. The high-NA objective is replaced with a lower-NA objective (Zeiss N-Achroplan 10$\times$, NA = 0.25) to extend the field of view and capture the image of the entire metasurface and its boundaries (this is done in all the real-space imaging experiments with the exception of those presented in \href{https://drive.google.com/file/d/1UojPoZWU_FrGLLe1S4LGxJJVOae51O8J/view?usp=drive_link}{Supplementary Video~3}, in which the high-NA objective is used). The real-space images are obtained with the spectrometer grating in the detection path, and therefore, each of the images is a convolution of the signal spectrum and the spatial intensity distribution along the horizontal direction. As a result, the SFG and SHG images of the same metasurface are projected in different areas of the camera sensor, separating the SFG signal without requiring a bandpass filter. Scanning the pump–probe delay ($\tau$) allows us to track the temporal evolution of the excited modes, while the real and momentum-space imaging enables direct visualization of their propagation and boundary-mediated mode conversion. 

\newpage

The same setup is used for the linear transmission measurements. By flipping one of the mirrors (FM1), the femtosecond laser beam is replaced with a beam from a quartz tungsten-halogen lamp (Thorlabs, QTH10/M), with wavelengths spanning a broad range from 200 to 2000 nm. The lamp output is collimated, spatially filtered, and polarized before entering the setup. The transmission signal is then collected and imaged using the same system.

\section{Numerical simulations of the metasurface modes}\label{sec:s3}

\begin{figure*}[h!]
    \centering
    \includegraphics[trim={0mm 3mm 0mm 3mm}, clip, width=\textwidth]{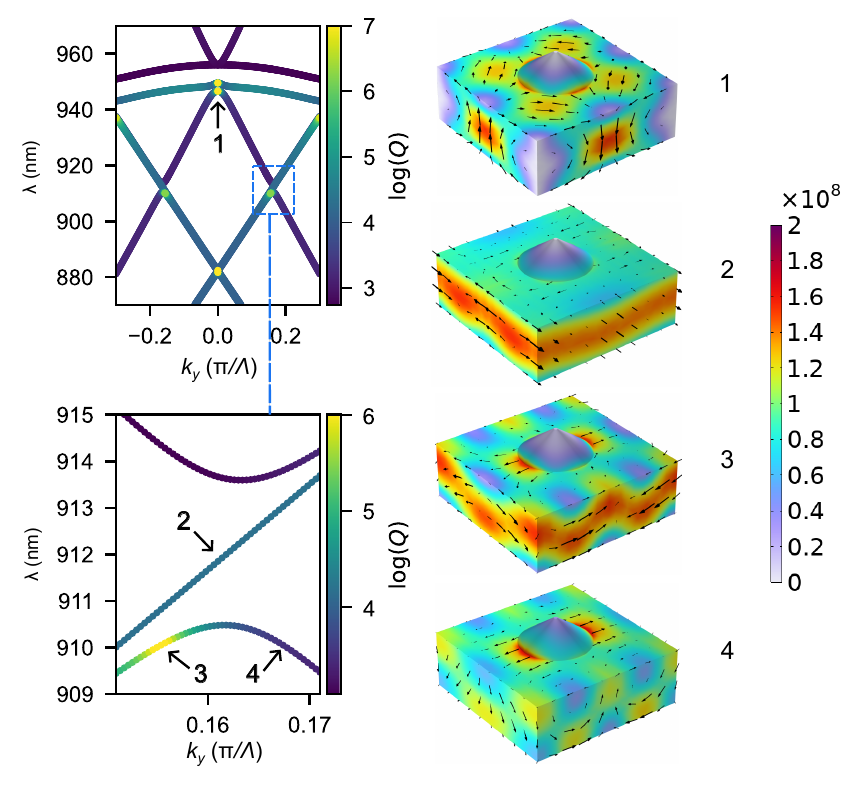}
    \caption{\textbf{Metasurface modes simulated in COMSOL}: Band structure (left, the same as in Fig.~2d) and electric-field distributions of four selected eigenmodes (right). In the plots on the right, the color shows the electric field norm, while the black arrows show the instantaneous electric field vectors.}
    \label{SIfig:3}
\end{figure*}

\newpage

To identify the experimentally observed metasurface modes, we present in Fig.~\ref{SIfig:3} the electric field distributions of the modes calculated by the eigenfrequency analysis in COMSOL Multiphysics. The presented modes include: one of the BICs at the $\upGamma$ point (mode~1), a band-folded guided mode which practically does not interact with the meta-atoms and is not observed in the experiments (mode~2), the off-$\upGamma$ BIC near the wavelength of 910 nm (mode~3), and the qBIC on the other side of the off-$\upGamma$ anticrossing point (mode~4). In the experimental results presented in Fig.~4, the pump pulses first excite mode~4, which subsequently transfers some of its power to mode~3 upon interaction with the metasurface boundary.

\section{Theoretical description of the SFG process}\label{sec:s5}

In our experiments, the pump pulses excite the high-$Q$ resonances, while the probe pulses are off-resonant. The electric-field vectors at the pump and probe frequencies $\omega_p$ inside the metasurface can be expressed as
\begin{equation}\label{eq:E}
\mathbf{E}^{(\omega_p)}(\mathbf{r},t)=\mathscr{E}^{(\omega_p)}(t)\,\hat{\mathbf{e}}^{(\omega_p)}(\mathbf{r}),
\end{equation}
where $p\in\{\text{pump},\text{probe}\}$, $\mathscr{E}^{(\omega_p)}(t)$ is the time-dependent amplitude, and $\hat{\mathbf{e}}^{(\omega_p)}(\mathbf{r})$ is the dimensionless space-dependent vector field normalized such that $\int_V |\hat{\mathbf{e}}^{(\omega_p)}(\mathbf{r})|^2 d^3\mathbf{r}=V$ (where $V$ is the volume of the nonlinear material producing the measured SFG signal). Consider a pump pulse arriving at the metasurface at time $t=0$. At time $t$ significantly longer than the pump pulse duration, $\mathscr{E}^{(\omega_{\text{pump}})}(t)$ can be expressed as
\begin{equation}\label{eq:epump}
\mathscr{E}^{(\omega_{\text{pump}})}(t)=\sqrt{A_{\text{pump}}}\, e^{-t/(2T)}e^{-i\omega_{\text{pump}} t-i\phi_{\text{pump}}},
\end{equation}
where $A_{\text{pump}}$ is proportional to the pump field intensity at its peak, $T$ is the characteristic decay time of the excited field, and $\phi_{\text{pump}}$ is the phase of the field. The probe pulse does not interact linearly with the metasurface modes and therefore can be regarded as a simple Gaussian pulse delayed with respect to the pump pulse by a time delay $\tau$: 
\begin{equation}\label{eq:eprobe}
\mathscr{E}^{(\omega_{\text{probe}})}(t)=\sqrt{A_{\text{probe}}} \,e^{-(t-\tau)^2/(2\sigma_{\text{probe}})^2}e^{-i\omega_{\text{probe}} t-i\phi_{\text{probe}}}.
\end{equation}
The components of the nonlinear polarization density $\mathbf{P}^{(\omega_{\text{pump}}+\omega_{\text{probe}})}(\mathbf{r},t)$ due to the SFG process can be expressed as
\begin{equation}\label{eq:P2}
P^{(\omega_{\text{pump}}+\omega_{\text{probe}})}_i(\mathbf{r},t)=\epsilon_0\sum\limits_{j\in\{x,y,z\}}\sum\limits_{k\in\{x,y,z\}}\chi^{(2)}_{ijk}E_j^{(\omega_{\text{pump}})}(\mathbf{r},t)E_k^{(\omega_{\text{probe}})}(\mathbf{r},t),
\end{equation}
where $E_i^{(\omega_p)}$ are the vector components of $\mathbf{E}^{(\omega_p)}(\mathbf{r},t)$, and the tensor elements $\chi^{(2)}_{ijk}$ are
\begin{equation}\label{eq:chi2}
\chi^{(2)}_{yyz}=\chi^{(2)}_{yzy}=\chi^{(2)}_{zyy}=-\chi^{(2)}_{xxz}=-\chi^{(2)}_{xzx}=-\chi^{(2)}_{zxx}=2d_{36},
\end{equation}
corresponding to the zinc-blende-type crystal lattice of GaInP with [100] crystallographic direction rotated by 45$^\circ$ in the $xy$-plane~\cite{stolt26}. At normal incidence, the pump and probe fields can only have the $x$ and $y$ components, which means that they can produce nonlinear polarization having only the $z$ component. Since this component cannot radiate in the normal direction (along $z$), the nonlinear emission vanishes for normally incident pump and probe fields (see Fig.~2e in the main article). Taking into account the specific form of $\chi^{(2)}$ shown in Eq.~(\ref{eq:chi2}), Eq.~(\ref{eq:P2}) can be written as
\begin{equation}\label{eq:P2_}
P^{(\omega_{\text{pump}}+\omega_{\text{probe}})}_i(\mathbf{r},t)=\beta_i(\mathbf{r})\, \mathscr{E}^{(\omega_{\text{pump}})}(t)\,\mathscr{E}^{(\omega_{\text{probe}})}(t),
\end{equation}
where
\begin{equation}\label{eq:beta}
\begin{pmatrix}\beta_x(\mathbf{r})\\\beta_y(\mathbf{r})\\\beta_z(\mathbf{r})\end{pmatrix}=2d_{36}\epsilon_0 \begin{pmatrix}-\hat{e}_x^{(\omega_{\text{pump}})}(\mathbf{r})\,\hat{e}_z^{(\omega_{\text{probe}})}(\mathbf{r})-\hat{e}_z^{(\omega_{\text{pump}})}(\mathbf{r})\,\hat{e}_x^{(\omega_{\text{probe}})}(\mathbf{r})\\\hat{e}_y^{(\omega_{\text{pump}})}(\mathbf{r})\,\hat{e}_z^{(\omega_{\text{probe}})}(\mathbf{r})+\hat{e}_z^{(\omega_{\text{pump}})}(\mathbf{r})\,\hat{e}_y^{(\omega_{\text{probe}})}(\mathbf{r})\\-\hat{e}_x^{(\omega_{\text{pump}})}(\mathbf{r})\,\hat{e}_x^{(\omega_{\text{probe}})}(\mathbf{r})+\hat{e}_y^{(\omega_{\text{pump}})}(\mathbf{r})\,\hat{e}_y^{(\omega_{\text{probe}})}(\mathbf{r})\end{pmatrix}.\vspace{2mm}
\end{equation}
The measured SFG signal can be evaluated from
\begin{multline}
I_{\text{SFG}}(\tau)\propto\int\limits_{-\infty}^{\infty}\int\limits_V\left|\mathbf{P}^{(\omega_{\text{pump}}+\omega_{\text{probe}})}(\mathbf{r},t)\right|^2 d^3 \mathbf{r}\,dt
=\mathbf{\beta}_{\text{eff}}\int\limits_{-\infty}^{\infty}\left|\mathscr{E}^{(\omega_{\text{pump}})}(t)\,\mathscr{E}^{(\omega_{\text{probe}})}(t)\right|^2 \,dt\\
=\mathbf{\beta}_{\text{eff}\,}A_{\text{pump}\,}A_{\text{probe}}\int\limits_{-\infty}^{\infty}\left|e^{-t/(2T)}e^{-(t-\tau)^2/(2\sigma_{\text{probe}})^2}e^{-i(\omega_{\text{pump}}+\omega_{\text{probe}}) t-i(\phi_{\text{pump}}+\phi_{\text{probe}})}\right|^2 dt,
\end{multline}
where
$\mathbf{\beta}_{\text{eff}\,}=\int_V\left[\,|\beta_x(\mathbf{r})|^2+|\beta_y(\mathbf{r})|^2+|\beta_z(\mathbf{r})|^2\,\right] d^3 \mathbf{r}$. The phase factors can be removed, yielding
\begin{equation}
I_{\text{SFG}}(\tau)\propto \mathbf{\beta}_{\text{eff}\,}A_{\text{pump}\,}A_{\text{probe}}\int\limits_{-\infty}^{\infty}e^{-t/T}e^{-(t-\tau)^2/(2\sigma^2_{\text{probe}})} dt .
\end{equation}
We can substitute $t$ with $t'+\tau$ to obtain
\begin{equation}\label{eq:exp1}
I_{\text{SFG}}(\tau)\propto Ae^{-\tau/T},
\end{equation}
where $A$ is a constant independent of $\tau$ and defined as
\begin{equation}\label{eq:A}
A= \mathbf{\beta}_{\text{eff}\,}A_{\text{pump}\,}A_{\text{probe}}\int\limits_{-\infty}^{\infty}e^{-t'/T}e^{-(t')^2/(2\sigma^2_{\text{probe}})} dt' .
\end{equation}
We fit most of the experimental SFG curves using a function similar to that in Eq.~(\ref{eq:exp1}):
\begin{equation}
I_{\text{SFG}}(\tau)= Ae^{-\tau/T}+C,
\end{equation}
where $A$, $T$, and $C$ are used as the fitting parameters ($C$ is added to account for a constant background that can appear in the measurements). Note that $I_{\text{SFG}}(\tau)$ can also reveal more complex dynamics of pump-induced fields beyond their simple exponential decay. For example, in the case of two beating modes, we can express $\mathscr{E}^{(\omega_{\text{pump}})}(t)$ as
\begin{equation}\label{eq:EA1A2}
\mathscr{E}^{(\omega_{\text{pump}})}(t)=\sqrt{A_1}\, e^{-t/(2T_1)}e^{-i\omega_1 t-i\phi_1}+\sqrt{A_2}\, e^{-t/(2T_2)}e^{-i\omega_2 t-i\phi_2},
\end{equation}
where $\sqrt{A_i}$ are the electric-field amplitudes of the modes with $i\in\{1,2\}$, $T_i$ are their individual decay times, $\omega_i$ are their resonant frequencies, and $\phi_i$ are their phases.
The decay curve in Fig.~3a in the main article is fitted by
\begin{multline}\label{eq:IA1A2}
I_{\text{SFG}}(\tau)\propto A'_1 e^{-\tau/T_1}+A'_2 e^{-\tau/T_2}+2\sqrt{A'_1 A'_2}e^{-\tau\left(1/T_1 + 1/T_2\right)/2}\cos{(\upDelta\omega \tau+\upDelta\phi)}\\
+A'_0 e^{-\tau^2/(2\sigma^2)}+C,\qquad
\end{multline}
where we have $\upDelta\omega=\omega_2-\omega_1$ and $\upDelta\phi=\phi_2-\phi_1$. $A'_1$ and $A'_2$ are constants defined similarly as $A$ in Eq.~(\ref{eq:A}). They are proportional to the field amplitudes $A_1$ and $A_2$ from Eq.~(\ref{eq:EA1A2}). The term $A'_0 e^{-\tau^2/(2\sigma^2)}$ corresponds to the direct cross-correlation of the pump and probe pulses due to their non-resonant frequency mixing in the nonlinear material. It is associated with the pump field that does not couple to the resonances. Since only a small fraction of the pump power is coupled to the resonances, this term dominates at $\tau=0$ and must be added when fitting a decay curve close to $\tau=0$, which we do for the curves that exhibit a beat pattern. To derive Eq.~(\ref{eq:IA1A2}), one has to modify Eq.~(\ref{eq:EA1A2}) by adding a term corresponding to the incident Gaussian pulse of the pump, similar to that of the probe in Eq.~(\ref{eq:eprobe}). The resulting cross-correlation component in Eq.~(\ref{eq:IA1A2}) has a width defined by $\sigma$, which depends on the durations of the pump and probe pulses, and which we treat as another fitting parameter.

The pump and probe pulses are incident on the metasurface at the same angle of incidence $\theta_{\text{in}}$ within the $yz$ incidence plane. Assuming that the momentum is conserved upon excitation, the components of $\hat{\mathbf{e}}^{(\omega_p)}(\mathbf{r})$ in Eq.~(\ref{eq:E}) can be expressed as
\begin{equation}\label{eq:ehat}
\hat{e}_i(\mathbf{r})=\hat{\mathcal{E}}^{(\omega_p)}_i(\mathbf{r})e^{iyk_p},
\end{equation}
where the in-plane momentum component of the field is \begin{equation}\label{eq:kp} k_p=2\pi\sin{(\theta_{\text{in}})}/\lambda_p,\end{equation} and $\hat{\mathcal{E}}^{(\omega_p)}(\mathbf{r})$ is a slowly varying envelope. In the case of the metasurface Bloch modes excited by the pump, $\hat{\mathcal{E}}^{(\omega_p)}(\mathbf{r})$ also includes periodic spatial modulation across the metasurface with period $\upLambda$. Inserting Eq.~(\ref{eq:ehat}) into Eqs.~(\ref{eq:P2_}) and (\ref{eq:beta}) gives
\begin{equation}\label{eq:P2__}
\mathbf{P}^{(\omega_{\text{pump}}+\omega_{\text{probe}})}(k_{\text{pump}},k_{\text{probe}})\propto e^{i(k_{\text{pump}}+k_{\text{probe}})y},
\end{equation}
which means that the SFG signal is emitted at $\theta_{\text{out}}$ defined through
\begin{equation}\label{eq:thout}
2\pi \sin{(\theta_{\text{out}})}/\lambda_{\text{SFG}} =  k_{\text{pump}}+k_{\text{probe}},
\end{equation}
\begin{equation}\label{eq:thout}
\lambda_{\text{SFG}} =  \frac{1}{1/\lambda_{\text{pump}}+1/\lambda_{\text{probe}}}.
\end{equation}
If the momentum of all the fields is conserved during the SFG process, i.e., both $k_{\text{pump}}$ and $k_{\text{probe}}$ are defined by Eq.~(\ref{eq:kp}), the SFG emission angle $\theta_{\text{out}}$ is equal to the incidence angle $\theta_{\text{in}}$. However, if the momentum at the pump frequency is changed by $\upDelta k$, the emission angle changes as:
\begin{equation}\label{eq:thout_}
2\pi \sin{(\theta'_{\text{out}})}/\lambda_{\text{SFG}} =  k_{\text{pump}}+k_{\text{probe}}+\upDelta k = 2\pi \sin{(\theta_{\text{in}})}/\lambda_{\text{SFG}}+\upDelta k.
\end{equation}
In the case of momentum reversal upon reflection from the metasurface boundary (see Fig.~3), the momentum shift is $\upDelta k = - 2 k_{\text{pump}}$, which gives the following relation:
\begin{equation}\label{eq:thout_}
2\pi \sin{(\theta'_{\text{out}})}/\lambda_{\text{SFG}} =  -k_{\text{pump}}+k_{\text{probe}} = 2\pi \sin{(\theta_{\text{in}})}\left(1/\lambda_{\text{probe}}-1/\lambda_{\text{pump}}\right)
\end{equation}
\begin{equation}\label{eq:thout_}
\Rightarrow\sin{(\theta'_{\text{out}})} =  \sin{(\theta_{\text{in}})}\frac{\lambda_{\text{pump}}-\lambda_{\text{probe}}}{\lambda_{\text{pump}}+\lambda_{\text{probe}}}.
\end{equation}
Since $\lambda_{\text{pump}}$ is about 930 nm and $\lambda_{\text{probe}}$ is 1040 nm, $\theta'_{\text{out}}$ is about 20 times smaller than $\theta_{\text{in}}$, so that the SFG signal is emitted almost exactly in the normal direction. In the case of boundary-mediated qBIC-BIC transition, $\upDelta k$ is much smaller, making $\theta'_{\text{out}}$ only slightly different from $\theta_{\text{in}}$.

\section{Supplementary videos for the case of beating modes}

At a near-normal incidence ($\theta_{\text{in}}$ = 0.84$^\circ$, corresponding to Fig.~3a in the main article), the pump simultaneously excites several modes in the vicinity of different band edges, giving rise to complex spatiotemporal dynamics revealed by \href{https://drive.google.com/file/d/15tvrOp-RzVq-pgoawZU2V850FSlp7Q6x/view?usp=drive_link}{Supplementary Video~2} and \href{https://drive.google.com/file/d/1UojPoZWU_FrGLLe1S4LGxJJVOae51O8J/view?usp=drive_link}{Supplementary Video~3}. Since the horizontal axis of the recorded images encodes both spatial coordinates and light frequency, the spatial envelopes of different modes appear slightly horizontally shifted with respect to each other. The videos show that the excited modes at different frequencies propagate in opposite directions, which is associated with the fact that, for a fixed angle of incidence on the same side of two different band edges (i.e., at higher and lower frequency), the bands have opposite slopes. This spatiotemporal behavior is clearly visible in \href{https://drive.google.com/file/d/1UojPoZWU_FrGLLe1S4LGxJJVOae51O8J/view?usp=drive_link}{Supplementary Video~3}, in which the pump is slightly focused and the signal is collected with a high-NA objective. Both videos show that the initially upward-propagating mode reverses its propagation direction after approximately 1.6 ps upon reflection from the metasurface boundary. Note that the pump initially excites modes near the upper and lower band edges, but the long-wavelength mode decays more quickly, as can be seen in \href{https://drive.google.com/file/d/17hIi1AKyztPxLzZ94w6-LDNWkGrg-NYP/view?usp=drive_link}{Supplementary Video~4}. The results presented in Fig.~3a contain a spectrally filtered SFG signal that corresponds to the qBICs excited only near the short-wavelength band edges.

\section{Supplementary SFG decay curves}\label{sec:s4}

\begin{figure*}[h!]
    \centering
    \includegraphics[width=1\textwidth]{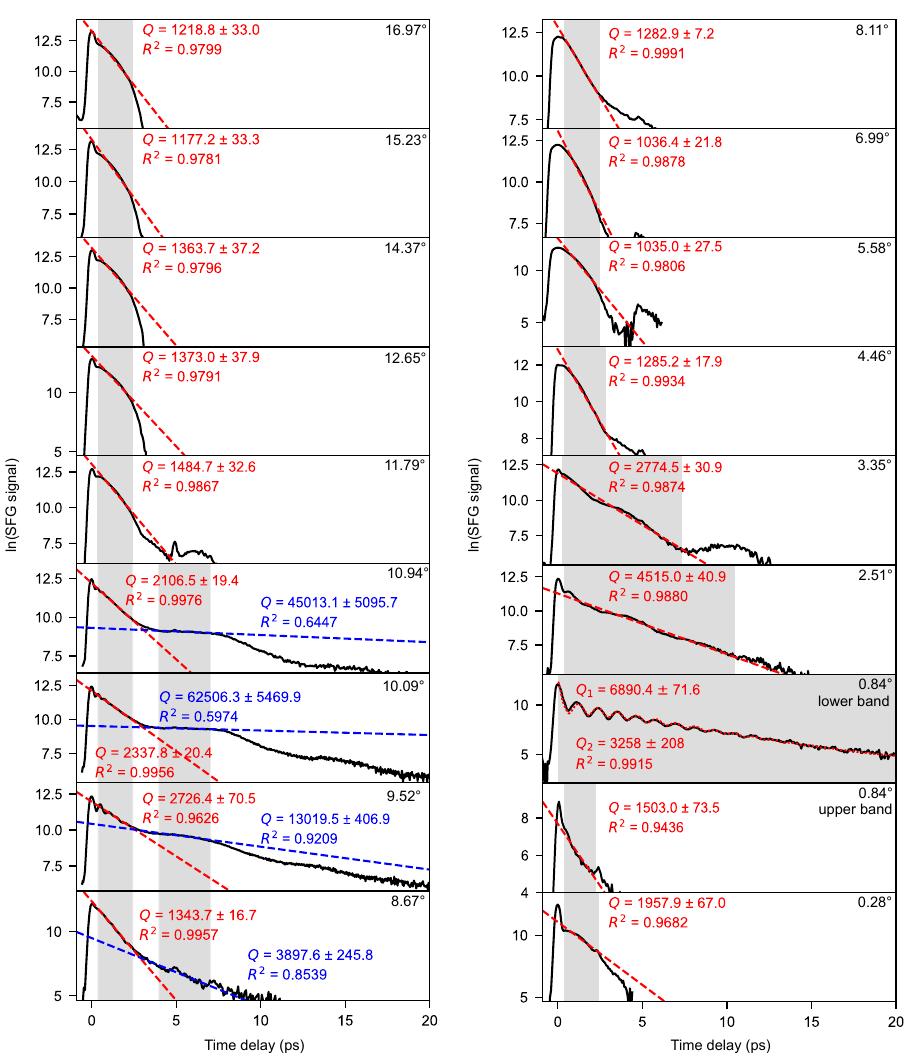}
    \caption{\textbf{SFG decay curves for various excited modes}, recorded at pump wavelengths and incidence angles matched to the locations of the modes in the frequency-momentum space. The incidence angle is indicated in the upper right corner of each plot. The black curves show the experimental data, and their theoretical fits are shown in red and blue. The gray-shaded regions indicate the fitting ranges.}
    \label{SIfig:4}
\end{figure*}

\begin{figure*}[h!]
    \centering
    \includegraphics[width=0.8\textwidth]{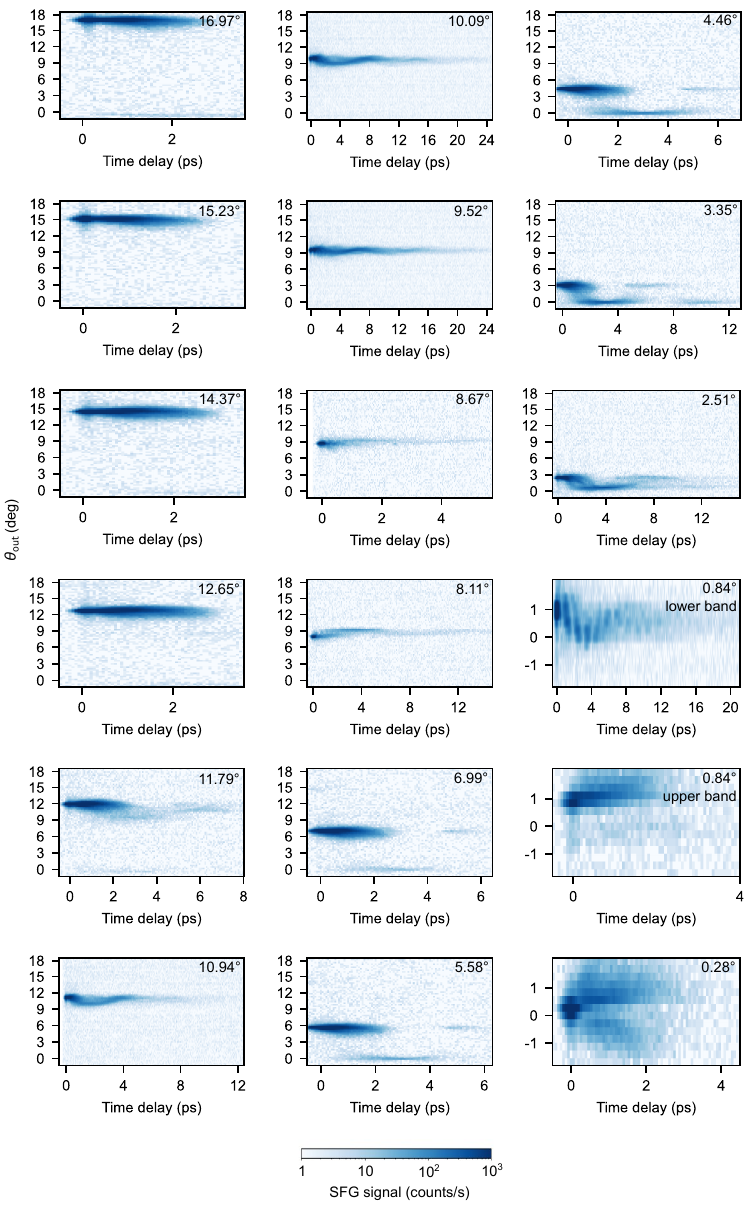}
    \caption{\textbf{Distributions of the SFG intensity over the emission angle ($\theta_{\text{out}}$)} as functions of the pump-probe delay. The plots correspond to the decay curves in Fig.~\ref{SIfig:4}.}
    \label{SIfig:5}
\end{figure*}

Figures~\ref{SIfig:4} and \ref{SIfig:5} show a large set of experimentally measured SFG decay curves at various angles of incidence ($\theta_{\text{in}}$) and pump wavelengths tuned in the range of 885--950 nm to approximately match the resonant frequencies of the modes. Note that the extracted $Q$ factors are most frequently of the order of 10$^3$, but increase dramatically near the $\upGamma$-point and off-$\upGamma$-point BICs. 

At $\theta_{\text{in}}$ = 0.84$^\circ$, the pump simultaneously excites a shorter-wavelength dark mode (``lower band'') and a longer-wavelength bright mode (``upper band''). The SFG emission enhanced by these two modes is analyzed separately, as indicated by the labels in the upper right corners of the plots. Figure~\ref{SIfig:4} shows theoretical fits and their $R^2$ values together with the extracted $Q$ factors and their uncertainties. Figure~\ref{SIfig:5} shows the temporal evolution of the emission-angle distribution ($\theta_{\text{out}}$) of the SFG signal for each of the decay curves in Fig.~\ref{SIfig:4}.

The spatiotemporal evolution of the excitations at $\theta_{\text{in}}$ = 0.84$^\circ$, 4.46$^\circ$ and 10.09$^\circ$ is presented in Supplementary Videos~\href{https://drive.google.com/file/d/15tvrOp-RzVq-pgoawZU2V850FSlp7Q6x/view?usp=drive_link}{2}, \href{https://drive.google.com/file/d/1UojPoZWU_FrGLLe1S4LGxJJVOae51O8J/view?usp=drive_link}{3}, \href{https://drive.google.com/file/d/100xDTb8_Y-GgyEPpWKHigE28dOBzvYah/view?usp=drive_link}{5}, and \href{https://drive.google.com/file/d/1gemvfnV6Pi8IrFCAQw65JPJYtFzb2WX6/view?usp=drive_link}{8}. These results reveal nontrivial dynamics that involve beating, reflection from the boundaries, and mutual coupling of the modes. To present a more conventional scenario that takes place in Figs.~\ref{SIfig:4} and \ref{SIfig:5}, we provide  \href{https://drive.google.com/file/d/19j8dtX3jrDV_IvF9TaDRStHC7CUgXdIY/view?usp=drive_link}{Supplementary Video~9} recorded at $\theta_{\text{in}}$ = 12.65$^\circ$. In this case, the excited mode simply propagates towards the boundary and only a small fraction of it is reflected. The mode mostly escapes from the metasurface without showing any complex dynamics.

\newpage

\begin{figure*}[h!]
    \centering
    \includegraphics[trim={0mm 2mm 0mm 2mm}, clip]{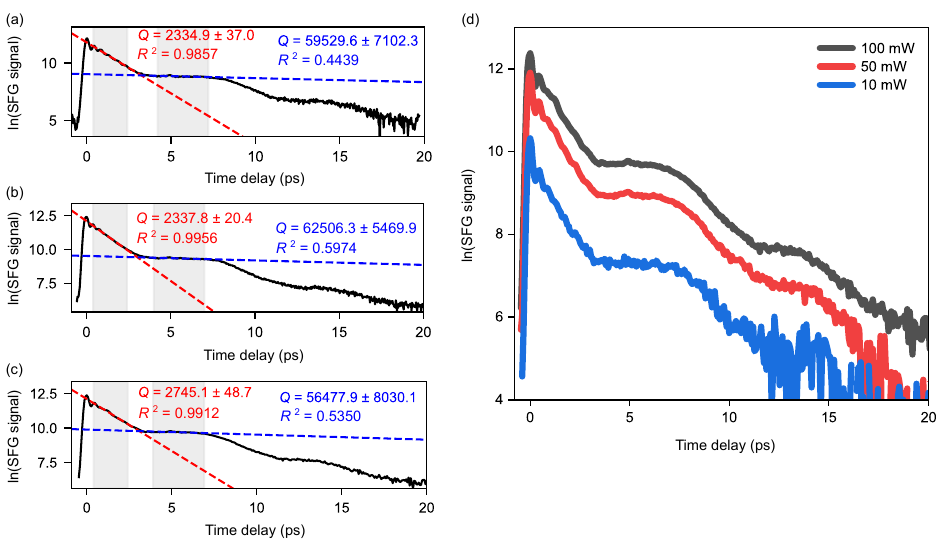}
    \caption{\textbf{Repeatability of the observation of boundary-mediated qBIC-BIC transition and the extracted values of the $Q$ factor.} \textbf{a}, SFG decay curve measured with the incidence angle controlled by a galvo mirror. \textbf{b}, SFG decay curve measured two months later under the same experimental conditions as in \textbf{a}, except that the galvo mirror was replaced by a new angle-tunable mirror and the whole setup was realigned. \textbf{c}, The same SFG curve as in \textbf{b}, measured one month later. \textbf{d}, A sequence of SFG curves obtained at different values of the pump power. The probe power was fixed at 50 mW. The black curve in \textbf{d} corresponds to the same experimental data as in \textbf{c}.}
    \label{SIfig:6}
\end{figure*}

Figure~\ref{SIfig:6}a, b, and c shows three repeated measurements of the same SFG decay curve. The measurements were conducted three times, with a three-month interval between the first and third measurements. In the meantime, the setup was upgraded (replacing galvo mirror with another angle-tunable mirror) and realigned. The boundary-mediated qBIC-BIC transition is observed in all the curves, and the extracted values of the $Q$ factor barely change. Moreover, Figure~\ref{SIfig:6}d shows that the shape of the decay curve is independent of the pump power.

\section{Additional factors affecting the observed temporal dynamics}

As shown in \hyperref[suppl]{Supplementary Fig.}~\ref{SIfig:1}, the metasurface boundary is formed by an abrupt termination of the periodic lattice of meta-atoms, but the underlying GaInP layer continues beyond it. This means that the fields of the excited qBIC Bloch modes can be partly converted into guided modes and propagate out of the metasurface. A fraction of the excited fields is reflected from the boundary and remains inside the metasurface. In contrast to the propagating fields excited by the pump, the probe fields are excited at a fixed location, forming a Gaussian spot that is approximately aligned with the center of the metasurface. Consequently, the SFG efficiency is affected by the time-varying spatial overlap between the qBIC and probe fields. Furthermore, the generated SFG fields need to be efficiently scattered by the meta-atoms out of the GaInP layer. Therefore, the SFG fields produced by the pump fields outside the metasurface do not contribute significantly to the measured signal. 

Due to the above factors, the decay rates revealed by the SFG measurements are governed not only by the intrinsic loss of the excited modes but also by their motion relative to the probe beam/metasurface area. This explains the abrupt change in the decay rate observed in the left plot of Fig.~3b. Initially, the excited qBIC propagates away from the brightest region of the probe in the form of a pulse and partially escapes from the metasurface, which accelerates the decay of the SFG signal. During a certain time period directly after the reflection from the metasurface boundary, the qBIC field no longer leaves the metasurface, but instead, propagates through the center of the probe spot, which reduces the observed decay rate. A small fraction of the fields propagating in the GaInP layer outside the metasurface can also be reflected from the boundaries of a second metasurface (located at a distance of about 300 $\upmu$m) and return to the original metasurface. This can be seen, for example, in \href{https://drive.google.com/file/d/100xDTb8_Y-GgyEPpWKHigE28dOBzvYah/view?usp=drive_link}{Supplementary Video~5} at a time delay of about 8--9 ps (which is outside the range of $\tau$ presented in Fig.~3b). 

\vspace{-3mm}
\bibliography{lib}